\documentclass[fleqn,usenatbib]{mnras}

\usepackage{newtxtext,newtxmath}

\usepackage[T1]{fontenc}
\usepackage{amsmath, mathtools}
\DeclareRobustCommand{\VAN}[3]{#2}
\let\VANthebibliography\thebibliography
\def\thebibliography{\DeclareRobustCommand{\VAN}[3]{##3}\VANthebibliography}

\usepackage{graphicx}	
\usepackage{amsmath}	

\usepackage[dvipsnames]{xcolor}

\title[3D simulation of MS merger]{Three-dimensional hydrodynamical simulations of an eccentric main-sequence star merger: implications for blue straggler formation}

\author[Chen, J.-Q., et al.]{Jing-Qi Chen $^{1,2,3}$, Chen Wang $^{4}$, Taeho Ryu $^{5,6}$, Pavan Vynatheya $^{7}$, Dengkai Jiang $^{1,2}$, Facundo D. Moyano $^{1,2}$, 
\newauthor Zhengwei Liu $^{1,2}$, Xuefei Chen $^{1,2}$, and Zhanwen Han $^{1,2}$\\
$^{1}$ Yunnan Observatories, Chinese Academy of Sciences, Kunming 650216, China; {\it zwliu@ynao.ac.cn}\\
$^{2}$ International Centre of Supernovae (ICESUN), Yunnan Key Laboratory of Supernova Research, Kunming 650216, P.~R.~China \\
$^{3}$ University of Chinese Academy of Sciences, Beijing 100049, China \\
$^{4}$ School of Astronomy and Space Science, Nanjing University, Nanjing 210023, China \\
$^{5}$ JILA, University of Colorado and National Institute of Standards and Technology, 440 UCB, Boulder, 80308 CO, USA \\
$^{6}$ Department of Astrophysical and Planetary Sciences, University of Colorado, 391 UCB, Boulder, CO 80309-0391, USA \\
$^{7}$ Canadian Institute for Theoretical Astrophysics, University of Toronto, 60 St George St, Toronto, ON M5S 3H8, Canada \\}

\date{Accepted XXX. Received YYY; in original form ZZZ}

\pubyear{2026}

\begin{document}
\label{firstpage}
\pagerange{\pageref{firstpage}--\pageref{lastpage}}
\maketitle

\begin{abstract}
{Blue straggler stars (BSSs) are found above the main-sequence turnoff (MSTO) of star clusters and are thought to form through mass transfer, stellar mergers, or collisions. Recent Gaia surveys show BSSs are abundant in intermediate-age open clusters with MSTO masses of $1.7$--$2.2\,\mathrm{M_\odot}$. Mergers of main-sequence stars on eccentric orbits offer a possible pathway to BSSs formation, but the associated mass loss, angular-momentum redistribution, and remnant structure remain poorly understood. We carry out three-dimensional (3D) smoothed particle hydrodynamics (SPH) simulations with the \texttt{Gadget-4} code of the dynamical coalescence of a $2\,\mathrm{M_\odot}$ and a $1\,\mathrm{M_\odot}$ MS binary. The binary is initialized on a bound eccentric orbit ($e = 0.75$), leading to deep contact and coalescence during the first periastron passage. The merger remnant is strongly oblate and differentially rotating. It contains $\sim 72\%$ of its angular momentum contained within a cylindrical radius of $3$ R$_\odot$, and its angular velocity remains below about 60\% of the local Keplerian value. The dynamical mass loss is modest ($\sim 0.037\,\mathrm{M_\odot}$, or $1.2\%$ of the initial binary mass). If the full rotational energy adopted in our spin-down estimate goes into unbinding material, the total mass loss could reach $\sim8.4\%$. Our results explore a possible pathway to BSS formation through the dynamical coalescence of an eccentric MS binary and the immediate structural and rotational properties of a potential BSS progenitor.}
\end{abstract}



\begin{keywords}
methods: numerical --- binaries: close --- stars: mass-loss --- stars: formation --- blue stragglers
\end{keywords}



\section{Introduction}
\label{sec:intro}
Blue straggler stars (BSSs) are located above and blueward of the main-sequence turnoff (MSTO) in the Hertzsprung–Russell diagram, appearing younger and bluer than other stars in the cluster \citep{Sandage1953,1955ApJ...121..616J,1958ApJ...128..174B}. They are observed in a wide range of stellar environments, including globular clusters \citep{Piotto_2004,2004MNRAS.349..129D,2008ApJ...678..564L}, dwarf spheroidal galaxies \citep{2012MNRAS.421..960S}, and open clusters \citep{Rain_2021,2021MNRAS.507.1699J,Li_2023}. Their existence requires a mechanism that increases stellar mass after cluster formation. BSSs offer a unique opportunity to understand the stellar dynamics and populations within their hosts \citep{Ferraro_2012,Wang2026}. Their properties are crucial for understanding stellar and binary evolution, as well as star cluster dynamics, including their frequencies \citep{Rain2024}, mass \citep{Geller_2012}, rotation \citep{Lovisi_2010,Bodensteiner_2023,Ferraro_2023}, and chemical composition \citep{2005AJ....129..466C,Perets_2014}. Three principal channels are commonly invoked to explain BSS formation, including collisions, mass transfer, and mergers. In dynamically dense systems, such as globular clusters, collisions can dominate \citep{Sills_2005,2017MNRAS.466..320H,2019MNRAS.482..231L,Ryu_2025}. In contrast, in lower-density environments such as open clusters, binary systems experiencing unstable mass-transfer are thought to be the main channel to produce mergers \citep{1964MNRAS.128..147M,1967AcA....17..355P,2006ApJ...646.1160A,Chen_2008,Ivanova_2014,Sun_2021}. However, the contributions of these channels for BSSs in a specific cluster remain uncertain. The formation channel for BSSs is expected to vary with cluster environment, age, and stellar density \citep{Mathieu_2025}. Eccentric stellar coalescence may arise naturally in hierarchical triple systems, where perturbations from a tertiary companion can excite the eccentricity of the inner binary through Kozai–Lidov oscillations \citep{Hamers_2022}. Such interactions may lead to close periastron passages, strong tidal interactions, or direct stellar collisions, potentially resulting in the formation of blue straggler stars \citep{Perets_2009,Perets_2014,Naoz_2014}. Dynamical interactions in star clusters can also produce highly eccentric binaries that subsequently merge \citep{Hypki_2012,Antonini_2016}.

Recent observational surveys have substantially improved the characterization of BSS populations, including masses \citep{Qin2025}, binary companions \citep{cinar2026}, and rotational properties \citep{Pancino2026}. Some BSS have a remarkable period–eccentricity distribution \citep{Mathieu_2009}. A Gaia DR2-based catalogue identifies 897 BSS candidates across 408 clusters, among which 27 of the 32 clusters with ages in the range $0.9$--$1.5\,\mathrm{Gyr}$ host a total of 196 BSS candidates \citep{Rain_2021}. It shows that BSSs are abundant in intermediate-age open clusters. The MSTO mass in this age range is $\sim 1.7$--$2.2\,\mathrm{M_\odot}$. Notable clusters in this age range are listed in Table~\ref{tab:clusters} of Appendix~\ref{app:clusters}. The widespread presence of BSSs across intermediate-age open clusters motivates further study of the physical processes involved in binary mergers. In particular, mass loss and angular momentum redistribution during the merger of low-mass MS binaries require further investigation. The coalescence of two MS stars is an intrinsically three-dimensional (3D) hydrodynamic process, involving rapid inspiral, shocks, and angular momentum redistribution. These processes determine how much mass can be dynamically ejected \citep{Schneider2026}. 1D models cannot self-consistently capture these effects. Previous 3D simulations of stellar mergers have been conducted using both smoothed particle hydrodynamics (SPH) and grid-based methods across a range of stellar masses and configurations \citep{2006ApJ...640..441L,Souza_2006,Lombardi_2011,Hwang2015,Motl_2017,MacLeod2020,Hatfull_2021,Schneider_2019,Vynatheya2026}. These simulations generally find that dynamical mass loss is modest, typically at the level of a few per cent or less \citep{Schneider_2019,Vynatheya2026}. However, they have focused predominantly on massive MS stars: \citet{Schneider_2019} simulated the merger of a $9\,\mathrm{M_\odot}$ and an $8\,\mathrm{M_\odot}$ binary, while \citet{Vynatheya2026} systematically studied collisions and mergers of stars with masses from 5 to $10\,\mathrm{M_\odot}$. The dynamical mass loss during a merger is sensitive to the internal structure of the merging stars. Stars in the $1$--$2\,\mathrm{M_{\odot}}$ range possess deep convective envelopes overlying radiative cores, whereas massive MS stars ($\gtrsim 4\,\mathrm{M_{\odot}}$) are convective in the core but radiative throughout the envelope \citep{Kippenhahn2013}. The convective envelope of a low-mass star is nearly isentropic. Turbulent convection homogenises the entropy on a dynamical timescale, producing a shallow entropy gradient \citep{Spruit1992}. In contrast, massive MS stars maintain steep entropy gradients in their radiative envelopes, so that shock-driven ejection must overcome a larger binding energy per unit mass \citep{Schneider_2020}. Another key aspect of stellar mergers is the redistribution of angular momentum \citep{Sandquist_1997,Sills_2005,2017MNRAS.466..320H}, which is also poorly constrained for low-mass mergers. The $1$--$2\,\mathrm{M_\odot}$ mass regime, directly relevant to BSS formation in intermediate-age open clusters, has not been explored by previous 3D merger simulations. We therefore perform SPH simulations of a $2\,\mathrm{M_\odot}+1\,\mathrm{M_\odot}$ merger to provide constraints on dynamical mass loss and angular momentum redistribution in this unexplored regime.

In this work, we investigate a possible pathway to BSS formation through the dynamical coalescence of an eccentric MS binary. We carry out 3D SPH simulations of $2\,\mathrm{M_\odot}+1\,\mathrm{M_\odot}$ merger, which is representative of binary systems at the MSTO of intermediate-age open clusters (age $\approx 0.9$--$1.5\,\mathrm{Gyr}$). Our study focuses on an eccentric, deep-contact merger and quantifies the dynamical mass loss, angular-momentum redistribution, and structure of the merger remnant. In Section~\ref{sect:method}, we describe our methods for creating stellar models and the setup of the hydrodynamics simulations. In Section~\ref{sect:results}, we present the numerical results from our simulation. Finally, we summarize our results and conclusions in Section~\ref{sect:discussion}.

\begin{figure}
    \centering
    \includegraphics[width=0.95\linewidth]{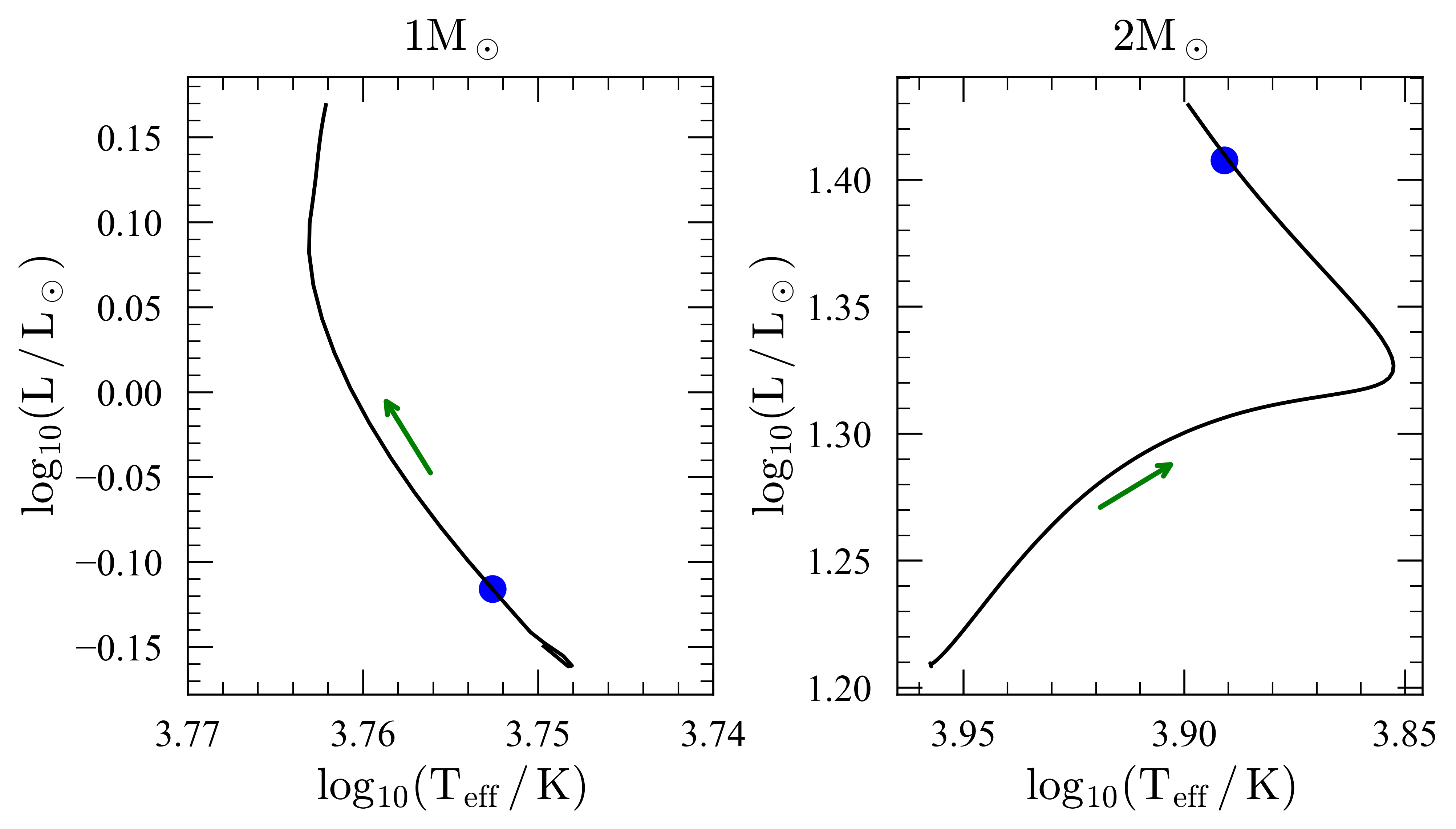}
        \caption{HR diagram of the initial stellar models. \textit{Left panel:} $1\,\mathrm{M_\odot}$ MS star. \textit{Right panel:} $2\,\mathrm{M_\odot}$ MS star. The black curves show the evolutionary tracks computed with \texttt{MESA}. The green arrows indicate the direction of evolution. The blue markers indicate the models at an age of $\sim 0.915\,\mathrm{Gyr}$. The $2\,\mathrm{M_\odot}$ star is near the MSTO, with $X_{\rm c} \approx 0.0022$. These models are representative of the MSTO population in intermediate-age open clusters and are adopted as the initial conditions for the SPH simulations.}
    \label{fig:HR}
\end{figure}

\section{Methods}
\label{sect:method}

\subsection{Initial MS stellar models}
\begin{figure} 
    \centering
    \includegraphics[width=0.95\linewidth]{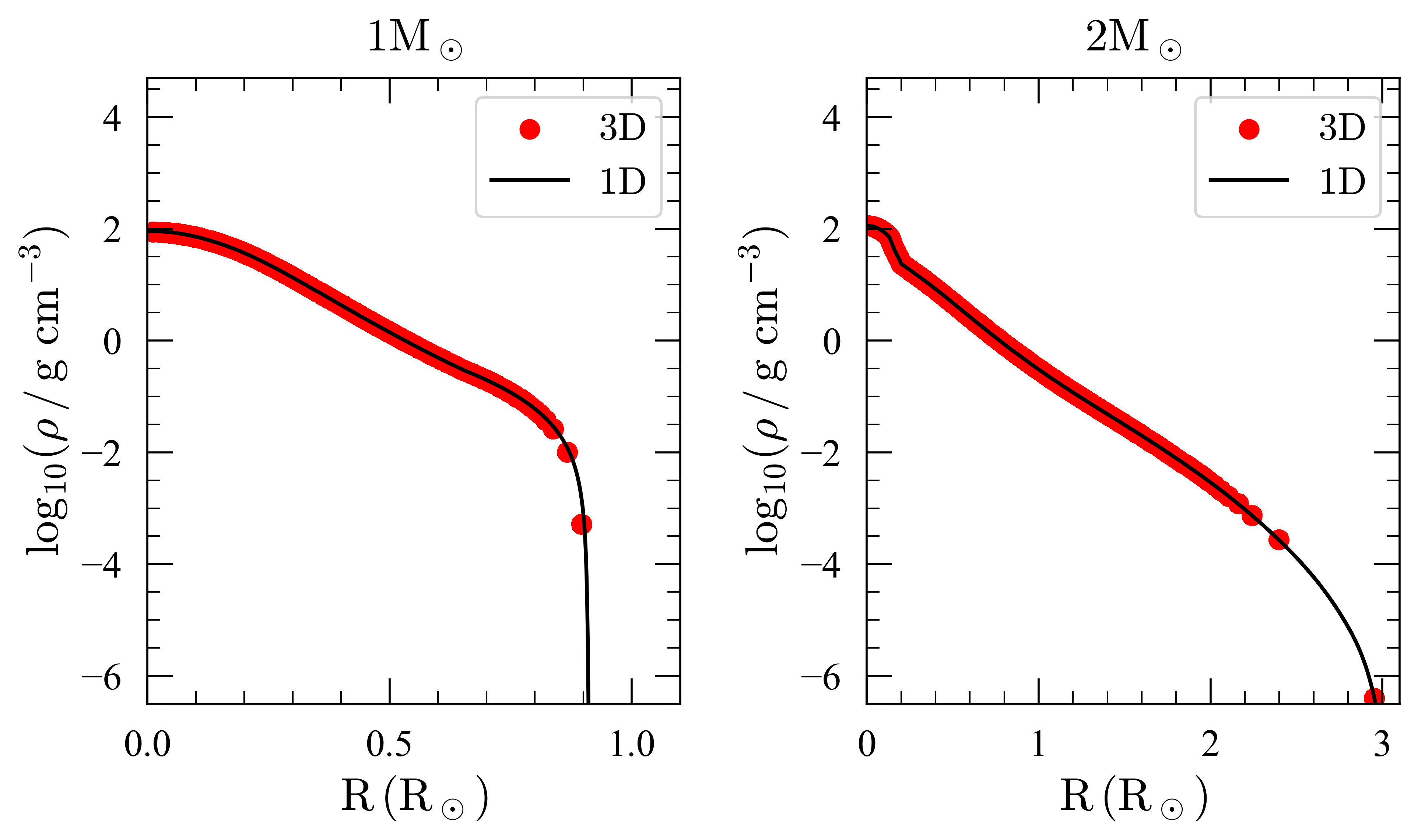}
        \caption{Radial density profiles of the initial stellar models after SPH reconstruction. \textit{Left panel:} $1\,\mathrm{M_\odot}$ MS star. \textit{Right panel:} $2\,\mathrm{M_\odot}$ MS star. The black solid lines show the 1D stellar structures computed with MESA, while the red dots denote the spherically averaged density profiles reconstructed from the 3D SPH particle distributions. The agreement demonstrates that the mapping from 1D to 3D preserves the internal structure of the stars.}
    \label{fig:1D_3D}
\end{figure}

To construct physically consistent initial conditions for the merger simulations, we first compute 1D stellar models using the stellar evolution code \texttt{Modules for Experiments in Stellar Astrophysics} (\texttt{MESA}, version r23.05.1; \citealt{Paxton_2010,Paxton_2013,Paxton_2015,Paxton_2018,Paxton_2019,Jermyn2023}). We adopt the default \texttt{MESA} equation of state, which combines the OPAL EOS \citep{Rogers2002} for the stellar interior with the HELM EOS for high-temperature regions and the SCVH EOS for low-temperature, low-density regimes \citep{Saumon1995}.  We adopt a donor mass of $2\,\mathrm{M_\odot}$ and accretor mass of $1\,\mathrm{M_\odot}$, corresponding to a mass ratio $q=2$. This mass and age configuration is representative of binary systems at the MSTO of intermediate-age open clusters. We evolved both stars at solar metallicity ($Z=0.02$). For the $2\,\mathrm{M_\odot}$ donor, we selected the model at an age of $0.915\,\mathrm{Gyr}$, where the central hydrogen mass fraction is $X_{\rm c} \simeq 0.0022$. This places the star at the very end of the main sequence. For the $1\,\mathrm{M_\odot}$ accretor, we used the model at the same age, with $X_{\rm c} \simeq 0.634$. Table~\ref{table1} shows the \texttt{MESA} derived parameters of the MS stellar models we consider, with the stellar dynamical timescale given by $t_{\mathrm{dyn}}=\left(r^3 / G m\right)^{0.5}$, where $m$ and $r$ are the star’s mass and radius, respectively. In Figure~\ref{fig:HR}, we show the initial 1D MS stellar models in the HR diagram. We then convert these 1D profiles of densities and internal energies to 3D SPH using the HEALPix-shell-layering procedure \citep{Górski_2005} from \citet{Joyce_2019}. The chosen particle numbers ($\sim 1.0\times10^6$ and $2.0\times10^6$ for the $1\,\mathrm{M_\odot}$ and $2\,\mathrm{M_\odot}$ stars, respectively) correspond to equal-mass particles. These numbers are sufficient to reproduce the initial 1D stellar structure. Appendix~\ref{appendix:resolution} shows that the material at densities below $\rho=10^{-4}\,\mathrm{g\,cm^{-3}}$ contributes less than $0.03\%$ of the total mass, and that this low-density region is preserved through the conversion and relaxation procedures. Since the shock-driven dynamical ejecta originate predominantly from the densely sampled interior and intermediate-density envelope, the limited particle coverage of the extreme surface layers does not bias the inferred mass loss. Figure~\ref{fig:1D_3D} shows a comparison between our SPH models and initial 1D models. The agreement indicates the mapping from 1D to 3D models retains the internal structure of the star. The hydrodynamics is followed with the smoothed particle hydrodynamics (SPH) code \texttt{Gadget-4} \citep{Springel_2001,Springel_2005,Springel_2008,Springel_2010,Springel_2021,Springel_2022,Pakmor_2012,Angulo_2012,Puchwein_2013,Hu_2014,Hopkins_2015,Nori_2018,Huang_2018,Weinberger_2020,Antonio_2020,Angulo_2021}, which we use for both the relaxation and the merger simulations. In this code, the SPH smoothing length $h_i$ is adaptive and is determined for each particle by requiring its smoothing kernel to contain approximately $N_{\rm ngb}=64$ neighbouring particles. For our equal-mass SPH particles, this condition corresponds approximately to
\begin{equation}\label{eq1}
\centering
\frac{4\pi}{3}h_i^3\rho_i \simeq N_{\rm ngb}m_{\rm SPH},
\end{equation}
where $\rho_i$ is the local density and $m_{\rm SPH}$ is the particle mass. The resulting adaptive smoothing length provides higher spatial resolution in dense regions and lower resolution in the diffuse outer layers. We use the same neighbour-number criterion throughout both the relaxation and merger simulations.

To damp out spurious numerical noise introduced by conversion and to recover hydrostatic equilibrium in the density profile, we relax our initial MS stellar models using \texttt{Gadget-4}. We apply a time-dependent damping force to relax our MS models \citep{2004MNRAS.351.1121R,Pakmor_2012,Ohlmann2016,Ohlmann_2017,Schneider_2019,Hatfull_2021}. The specific force is given by
\begin{equation}\label{eq2}
\centering
\dot{\boldsymbol{v}}=-\frac{1}{\tau} \boldsymbol{v} ,
\end{equation}
where $v$ is the velocity vector of an SPH particle and $\tau$ is the damping timescale. The damping timescale $\tau$ controls the strength of the damping term. We start with a large damping force that decreases with time and is eventually switched off completely. Afterwards, the simulation continues briefly. A successful relaxation is indicated by the object remaining in equilibrium with negligible particle motions.  If this condition is not achieved, the relaxation parameters must be adjusted. We vary the damping timescale with time as \citep{2004MNRAS.351.1121R,Pakmor_2012,Ohlmann2016,Ohlmann_2017,Schneider_2019,Hatfull_2021}
\begin{equation}\label{eq3}
\frac{1}{\tau}=
\begin{dcases}
\frac{1}{\tau_0} & t \leq 0.2 t_{\max} \\[1ex]
\frac{1}{\tau_0 \times 10^{\frac{3\left(t-0.2 t_{\max}\right)}{0.6 t_{\max}}}} 
    & 0.2 t_{\max} \leq t \leq 0.8 t_{\max} \\[1ex]
0 & t > 0.8 t_{\max} 
\end{dcases}
\end{equation}

\begin{figure}
    \centering
    \includegraphics[width=0.88\linewidth]{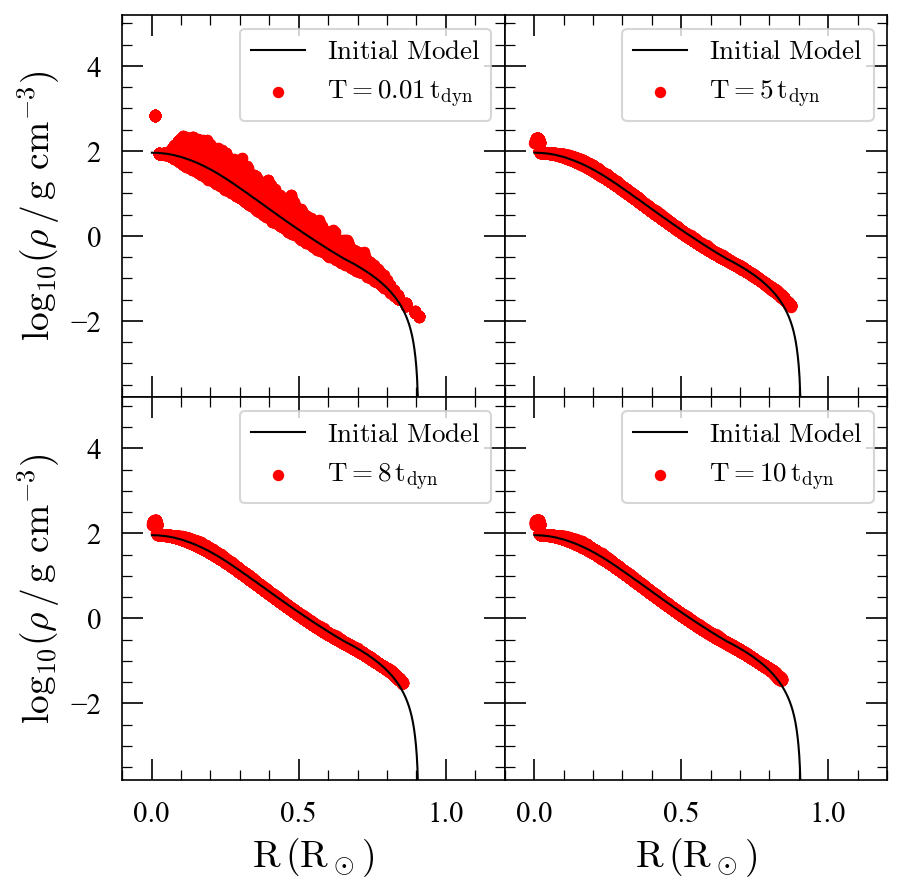}
        \caption{Relaxation of the $1\,\mathrm{M_\odot}$ SPH model. The black solid line shows the initial 1D density model, while red dots represent the SPH profiles at different times, expressed in units of the dynamical time. The model converges rapidly toward hydrostatic equilibrium within a few dynamical timescales.}
    \label{fig:relax1}
\end{figure}

\begin{figure}
    \centering
    \includegraphics[width=0.88\linewidth]{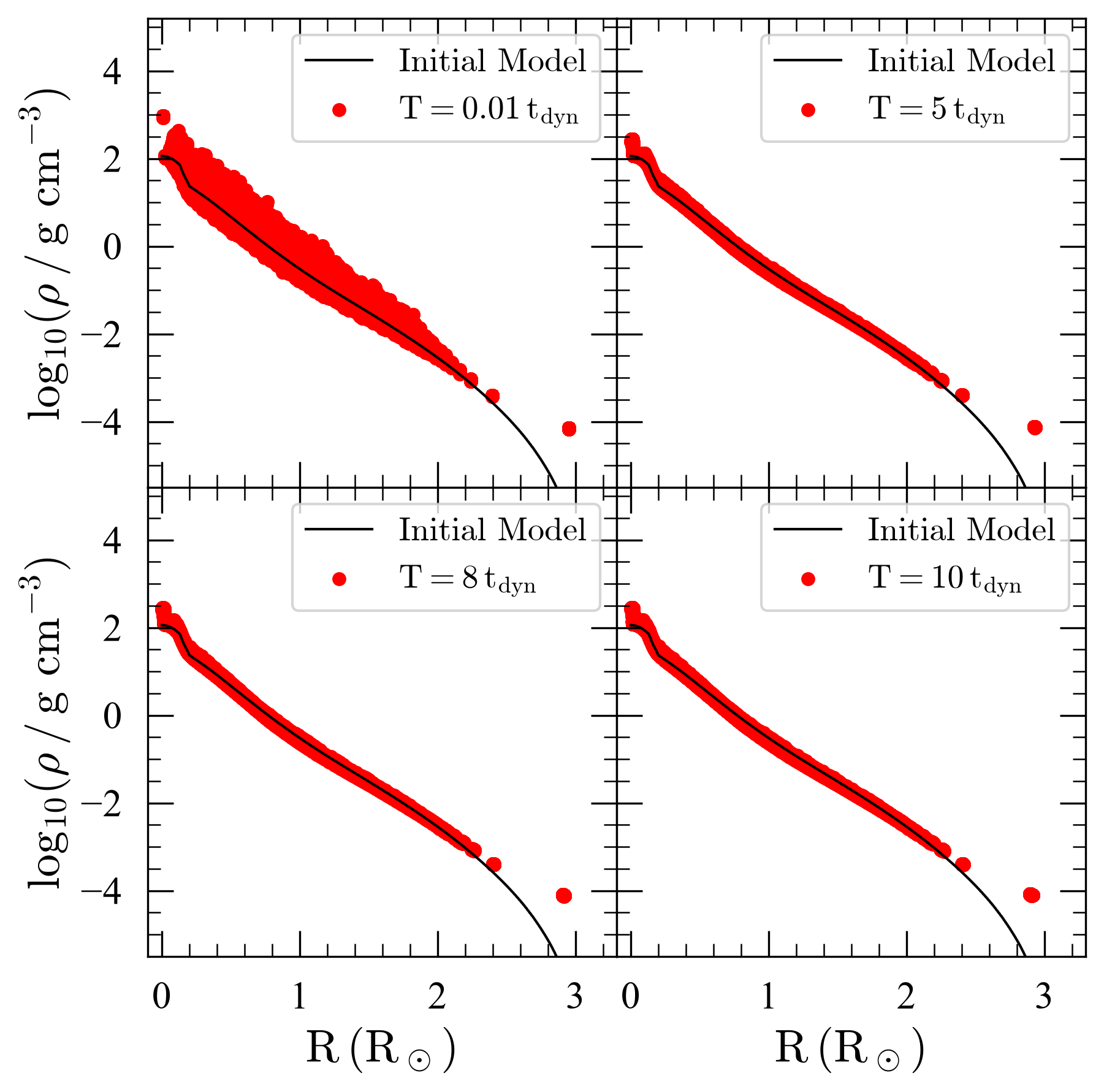}
        \caption{Same as Figure 3, but for the $2\,\mathrm{M_\odot}$ MS star. The relaxed SPH configuration closely reproduces the initial stellar structure, confirming the stability of the setup.}
    \label{fig:relax2}
\end{figure}

We run the relaxation for a total time $t_{\max }$, which is chosen to be $10\,t_\mathrm{dyn}$. And we therefore test a series of $\tau_0$ and select the value that minimizes the root-mean-square (RMS) deviation of the final relaxed density profile from the original 1D stellar model. The choice for our MS stellar models is $\tau_0 = 20\,\rm{s}$. Figure~\ref{fig:relax1} and Figure~\ref{fig:relax2} show the density profiles during relaxation for $1\,\mathrm{M_\odot}$ and $2\,\mathrm{M_\odot}$ MS stars, respectively. The final relaxed configurations show good agreement with the corresponding 1D stellar models. We quantitatively evaluate the relaxation degree using the RMS deviations of density and specific internal energy profiles, together with the residual gas motions. The detailed definitions and diagnostics for different stellar masses and snapshots are provided in Appendix \ref{app:relaxation}. For both stars, these diagnostics converge to RMS deviations of $\lesssim 0.06$\,dex in density and $\lesssim 0.07$\,dex in specific internal energy. The residual Mach numbers remain at $\langle{\cal M}\rangle \lesssim 0.003$. These results confirm that the relaxed models reproduce the 1D stellar structure to within a few per cent and are in a subsonic, hydrostatically stable state. 

\begin{table}
\begin{center}
\caption{Parameters of the $\sim 0.9\,\mathrm{Gyr}$ MS stellar models with metallicity $Z=0.02$. The columns list the stellar mass $m$, central hydrogen mass fraction $X_{\rm c}$, radius $r$, dynamical timescale $t_{\rm dyn} =(r^3/Gm)^{0.5}$, and the number of SPH particles $N_{\rm particles}$ adopted in the simulation.}
\begin{tabular}{ccccc}
\hline\noalign{\smallskip}
$m$ [$\mathrm{M_\odot}$] & $X_{\rm c}$ & $r$ [$\mathrm{R_\odot}$] & $t_{\rm dyn}$ [s] & $N_{\rm particles}$ [$\times 10^6$] \\
\hline 
2.0 & 0.0022 & 2.80 & 5267 & 2.0 \\
1.0 & 0.634 & 0.91 & 1384 & 1.0 \\
\noalign{\smallskip}\hline
\label{table1}
\end{tabular}
\end{center}
\end{table}

\subsection{Construction of binary stars}
We perform 3D simulations of an eccentric merger using \texttt{Gadget-4}. We investigate the merger of $2\,\mathrm{M_\odot}+1\,\mathrm{M_\odot}$ during a deep-contact encounter. The binary is set up in two stages. First, the relaxed stellar models are placed on a wide, nearly circular orbit at a separation of $a_{\rm relax}=10\,\mathrm{R_\odot}$ and evolved for approximately half an orbital period. This preliminary stage allows the stars to respond to the companion's gravitational field before the merger orbit is imposed, following the general motivation for binary relaxation in SPH simulations \citep{Lajoie_2010}. The wider separation reduces tidal oscillations (Appendix~\ref{app:tidal_osc}). Second, the two stars are extracted from the wide orbit and re-placed on a new eccentric orbit, with new positions and velocities, so that they begin the merger at apocentre. The orbit is constructed such that the donor star fills its Roche lobe. The Roche lobe radius is computed using the analytic approximation of \citet{1983ApJ...268..368E}:
\begin{equation}\label{eq4}
    \centering
\frac{R_{L_1}}{a} \approx \frac{0.49 q_1^{2 / 3}}{0.6 q_1^{2 / 3}+\ln \left(1+q_1^{1 / 3}\right)},
\end{equation}
where $R_{\rm L1}$ is the Roche-lobe radius of the donor star and $q_1$ is the mass ratio of the system. Since the radius of the donor is $2.80\,\mathrm{\mathrm{R_\odot}}$ and $q=2$, the separation at which the donor just fills its Roche lobe is $a_{\rm RLOF}=6.36\,\mathrm{\mathrm{R_\odot}}$. Our binary has a semi-major axis $a=4.00\,\mathrm{R_\odot}$, which is smaller than $a_{\rm RLOF}$, so the orbit lies mostly inside the Roche-lobe-overflow regime. The realized orbital parameters, measured directly from the initial conditions, are semi-major axis $a=4.00\,\mathrm{R_\odot}$, eccentricity $e=0.75$, apocentre (the initial separation) $r_{\rm apo}=7.00\,\mathrm{R_\odot}$, and pericentre $r_{\rm peri}=1.00\,\mathrm{R_\odot}$. Since $r_{\rm peri}$ is smaller than the sum of the stellar radii ($R_1+R_2\approx3.7\,\mathrm{R_\odot}$), the first periastron passage brings the two stars into deep contact rather than initiating a gentle Roche-lobe overflow. Our setup is therefore an eccentric, deep-contact configuration that compresses the late inspiral of a merger into a single passage. Moreover, the initial placement at apocentre ($r_{\rm apo}=7.00\,\mathrm{R_\odot}$) keeps the two stars from overlapping at the start of the simulation. This avoids the spurious tidal distortions that would arise if the binary were initialized directly at the Roche-lobe-overflow separation. A milder eccentricity would also reach contact (the natural plunge of a tidally unstable binary has $e\approx0.40$; Appendix~\ref{app:inspiral}), but the larger value $e=0.75$ compresses the merger into the shorter timescale, at the cost of sampling the low-angular-momentum (Appendix~\ref{app:orbital}). With the orbital parameters fixed in this way, the two stars are initialized in rigid rotation with angular velocity $\Omega_0 = 2.94\times10^{-5}\,\mathrm{rad\,s^{-1}}$, equal to the orbital angular velocity at apocentre (i.e.\ synchronously rotating at the initial separation), whose spin angular momentum contributes only ${\sim}1.8\%$ of the orbital angular momentum.

\begin{figure*}
    \centering    
    \includegraphics[width=0.75\linewidth]{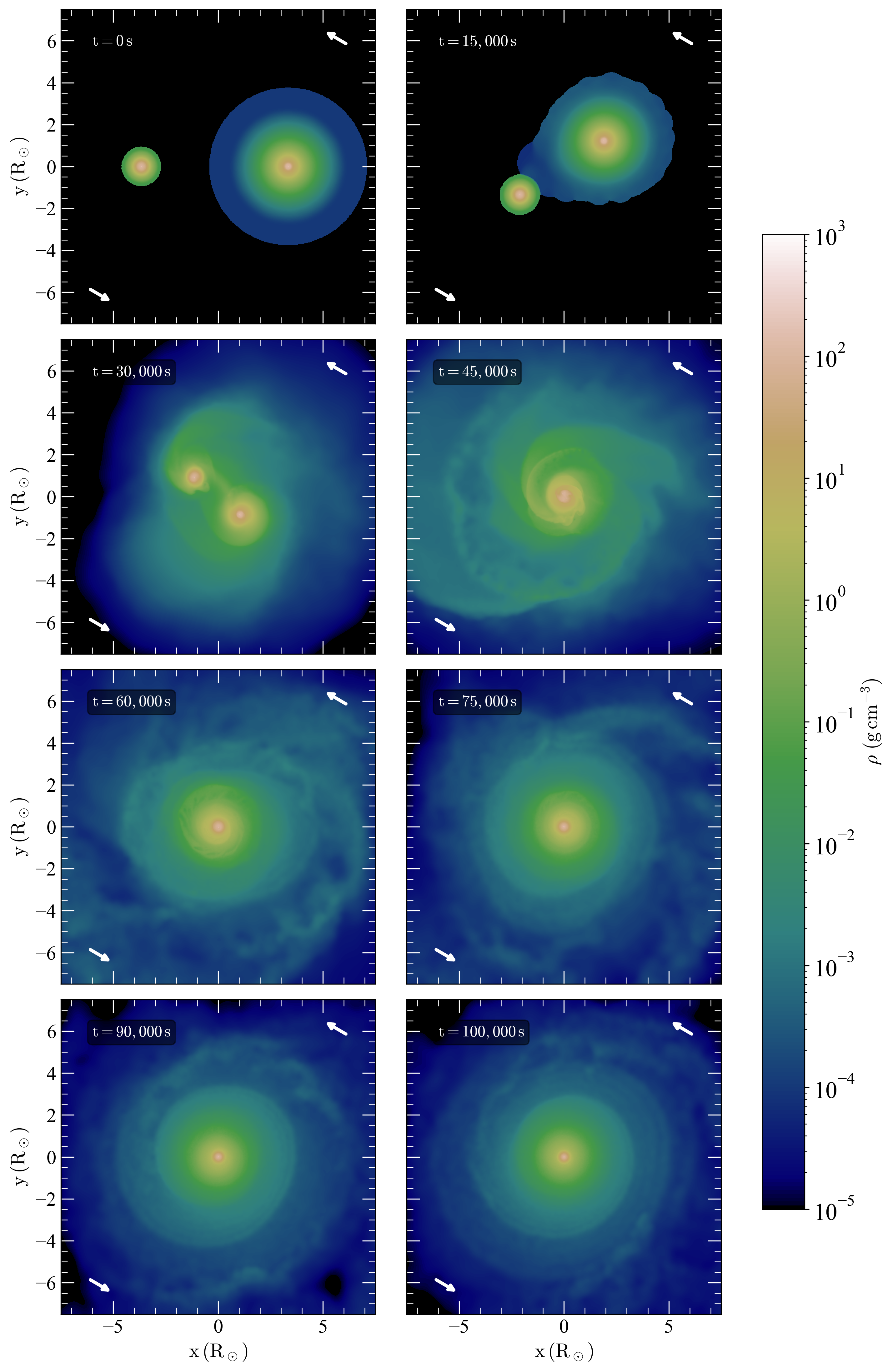}
    \caption{Snapshots of the merger process in the orbital plane. The simulation illustrates the dynamical process from binary contact and the stripping of stellar envelopes in the shared gaseous envelope phase to the final coalescence into a single central object. The white arrow indicates the direction of the velocity.}
    \label{fig:merger}
\end{figure*}

\section{The results and discussions}
\label{sect:results}
\subsection{The merger of two main-sequence stars}
\label{sect:merger_process}

The merger proceeds through a rapid dynamical inspiral. The tidal torques and hydrodynamic drag efficiently extract orbital energy, causing the stellar cores to spiral inward within a shared envelope. The final inspiral occurs on a timescale comparable to a few dynamical times of the donor star. We show the evolution for the merger between $2\,\mathrm{M_\odot}$ and $1\,\mathrm{M_\odot}$ MS stars and their merger remnant in Figure \ref{fig:merger}. During this phase, shocks develop at the interface of the two envelopes. Material is stripped from both stars and redistributed into an extended, rotationally flattened configuration surrounding the central remnant. The donor core is disrupted and assimilated into the accretor envelope, forming a single, rapidly rotating object.

\begin{figure*}
    \centering
    \includegraphics[width=0.88\linewidth]{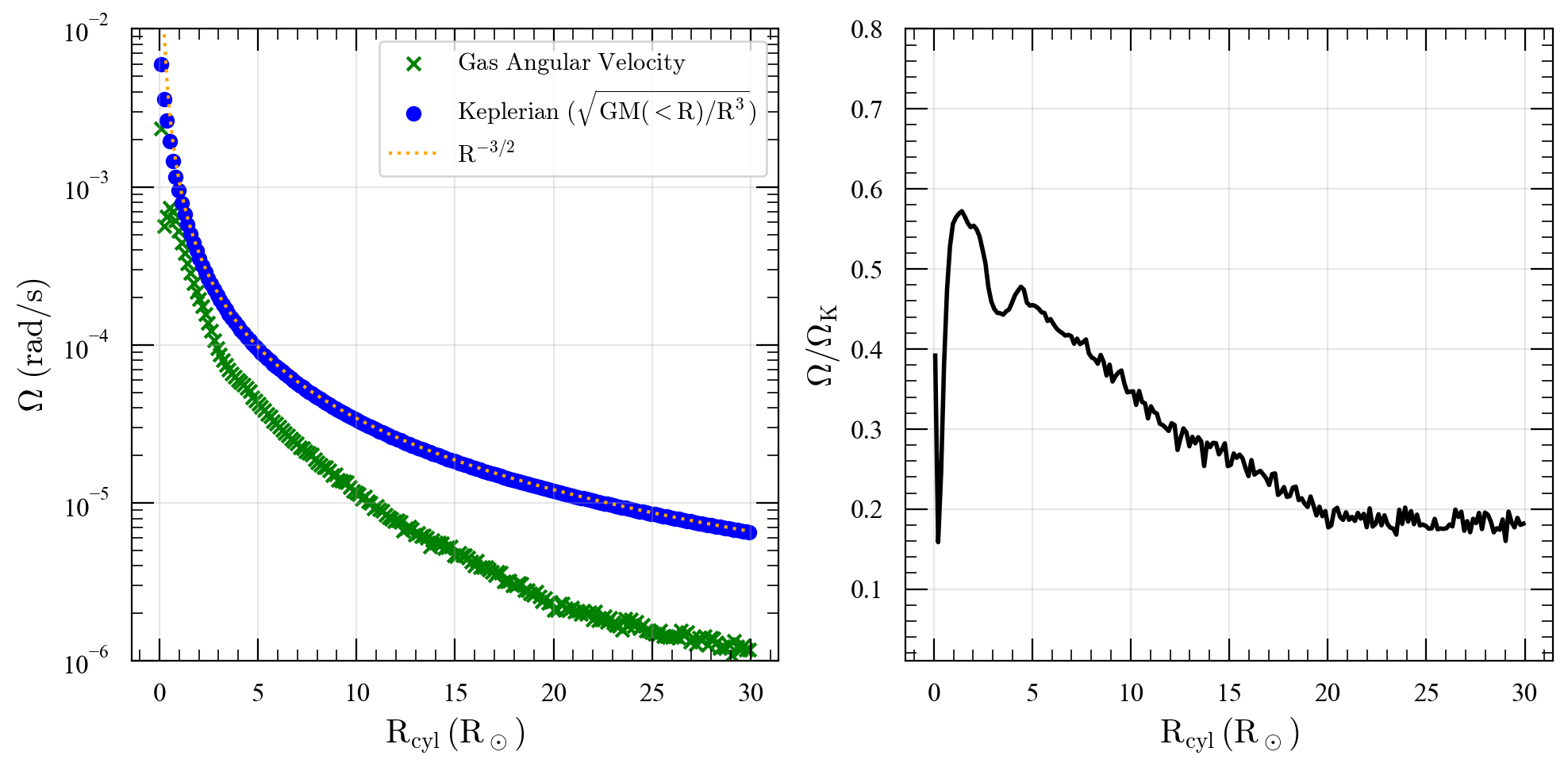}
        \caption{Angular velocity structure of the merger remnant. \textit{Left panel}: Mean gas angular velocity $\Omega$ (green crosses) as a function of cylindrical radius. Blue circles show the Keplerian angular velocity computed from the enclosed mass. The dotted orange line indicates the $\Omega \propto R^{-3/2}$ scaling expected for Keplerian rotation at large radii. \textit{Right panel}: Ratio between the gas angular velocity and the local Keplerian value, $\Omega/\Omega_{\rm K}$, as a function of cylindrical radius. The remnant rotates below the Keplerian limit, indicating that the outer envelope is pressure-supported rather than centrifugally supported.}
    \label{fig:kepler}
\end{figure*}

After the dynamical merger, we analyze the structure of the remnant. Our goal is to understand its stability and rotational support. The remnant features a pressure-supported core and a rotationally flattened envelope. Such a post-merger configuration is qualitatively similar to post-merger configurations observed in other 3D hydrodynamic simulations \citep{Schneider_2019,Shiber_2024,Vynatheya2026}. In Figure \ref{fig:kepler} we show the azimuthally mass-averaged angular velocity profile of the merged object at $z = 0$ as a function of cylindrical radius $R$. The angular velocity here is $\Omega=\left(x v_y-y v_x\right) / R^2$, where $x$, $y$ are positions and $v_x$, $v_y$ are velocity components in the orbital plane, both measured relative to the centre of mass of the merger remnant, and $R$ is the cylindrical radius. Material must be pressure supported since it is well below the local Keplerian velocity, defined as the angular velocity required for pure rotational support, $\Omega_K(R)=\sqrt{(1 / R) d \Phi_g / d R}$, where $\Phi_g$ is the gravitational potential. On large distances, the inner mass becomes nearly a constant and $\Omega_K(R)=\sqrt{GM/R^3}$, demonstrating the presence of an extended structure that retains a large fraction of the system’s specific angular momentum. On the same figure we plot $R^{-3/2}$ relation normalized to the total mass of $M_T = 3\,\mathrm{M_\odot}$. The gas is below the local Keplerian angular velocity. It indicates there is an extended envelope. The formation of this envelope plays a crucial role in regulating the angular momentum budget of the merger remnant, allowing the central object to avoid reaching critical rotation immediately after coalescence. Moreover, the envelope provides a natural channel for subsequent angular momentum transport through viscous processes, hydrodynamic torques, and possibly magnetic braking, thereby influencing the long-term rotational evolution of the resulting BSSs \citep{Leiner_2018,Wang2020,Sun2022}. The envelope may also facilitate delayed mass loss, as material in the outer regions can be gradually expelled during the post-merger relaxation phase.

\begin{figure}
    \centering
    \includegraphics[width=\columnwidth]{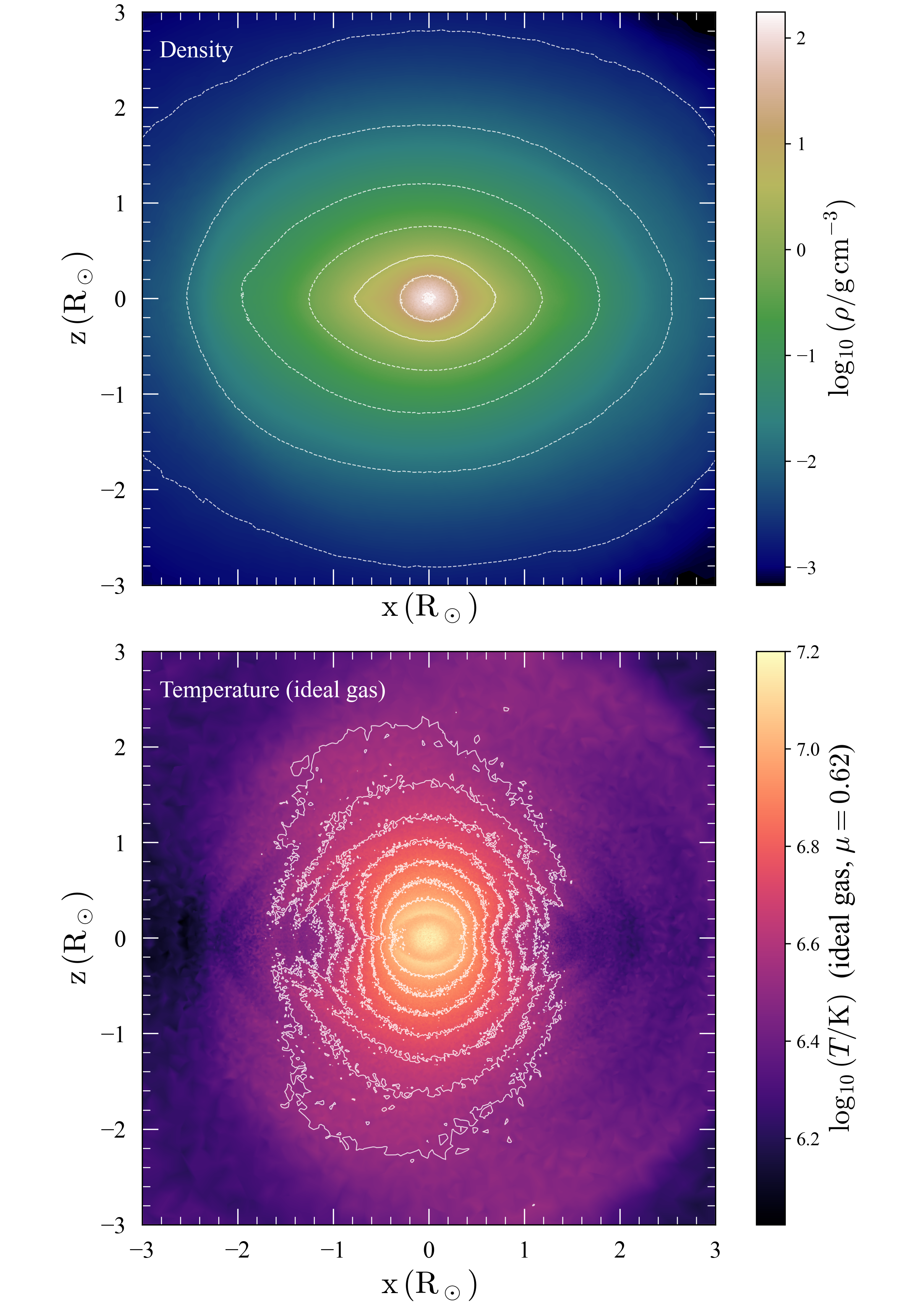}
    \caption{Density (\textit{upper panel}) and temperature (\textit{lower panel}) of the merger remnant in the meridional ($x$--$z$) plane at $t = 100{,}000$\,s.  White contours mark isodensity (upper) and isothermal (lower) surfaces. The remnant forms a centrally condensed object surrounded by an extended envelope. The density structure is relatively smooth and nearly axisymmetric, whereas the temperature distribution retains significant asymmetries and is rather irregular. The irregular outer temperature contours reflect residual turbulent motions from the recent coalescence.}
    \label{fig:yz_snapshot}
\end{figure}

\begin{table}
    \centering
    \caption{Equatorial and polar radii of the merger remnant at
    $t = 100{,}000$\,s at four isodensity surfaces.}
    \label{tab:axis_ratio}
    \begin{tabular}{cccc}
    \hline
    $\log_{10}(\rho\,[\mathrm{g\,cm^{-3}}])$ &
    $R_\mathrm{eq}$\,[$R_\odot$] &
    $R_\mathrm{pole}$\,[$R_\odot$] &
    $R_\mathrm{eq}/R_\mathrm{pole}$ \\
    \hline
    $-2$ & 2.85 & 1.92 & 1.48 \\
    $-1$ & 1.96 & 1.13 & 1.73 \\
    $\phantom{-}0$ & 1.17 & 0.62 & 1.89 \\
    $+1$ & 0.57 & 0.29 & 1.94 \\
    \hline
    \end{tabular}
\end{table}

The remnant has relaxed into a centrally condensed object surrounded by an extended envelope, while still retaining signatures of rapid rotation and incomplete thermal relaxation. Figure~\ref{fig:yz_snapshot} shows the density and temperature distributions of the merger remnant in the meridional ($x$--$z$) plane at $t = 100{,}000$\,s. The density structure exhibits a smooth centrally concentrated profile with a peak density of $\rho \sim 10^{2}\,\mathrm{g\,cm^{-3}}$ in the innermost region. The outer envelope gradually decreases in density and extends to radii of several solar radii. The remnant also shows a rotational flattening, with the equatorial direction being more extended than the polar direction. The remnant is moderately oblate. Table~\ref{tab:axis_ratio} lists the equatorial and polar radii of the merger remnant measured at four isodensity levels at $t = 100{,}000$\,s. The axis ratios $R_\mathrm{eq}/R_\mathrm{pole} \approx 1.5$--$1.9$ reach or modestly exceed the classical Von~Zeipel limit of ${\approx}1.5$, which provides a reference value for the maximum rotational deformation expected for a star in hydrostatic equilibrium with near-critical rotation \citep{Maeder_1999}. Although this limit does not directly apply to our merger remnant, which is differentially rotating and far from thermal equilibrium, it provides a useful benchmark for interpreting the origin of the observed deformation. The von~Zeipel theorem strictly applies to uniformly rotating, barotropic bodies in hydrostatic equilibrium. Therefore, the radius ratio derived from this theorem should not be interpreted as a strict limit for our dynamically evolving merger remnant. Instead, the comparison shows that the flattening observed immediately after coalescence is associated with the transient redistribution of angular momentum and turbulent envelope structure rather than a stable rotation-supported equilibrium configuration. Figure~\ref{fig:kepler} shows $\Omega/\Omega_K \lesssim 0.6$ at all radii, indicating that centrifugal forces do not dominate the global force balance. Therefore, the axis ratios should not be interpreted as evidence for rotational breakup or centrifugal mass shedding. Instead, they arise from the transient, turbulent structure of the post-merger envelope and the incomplete thermal relaxation of the remnant. Compared with the relatively smooth density profile, the temperature structure remains more irregular and asymmetric, particularly in the outer layers. The persistence of thermal asymmetries implies that the remnant has not yet reached complete thermal equilibrium, even though the global density structure has largely relaxed. The outer envelope exhibits extended regions with temperatures above $10^{6}\,\mathrm{K}$ despite their relatively low densities. This demonstrates that a significant fraction of the released orbital energy has been converted into thermal energy rather than being entirely used to unbind mass. Such a thermally inflated envelope is a characteristic feature found in previous hydrodynamic simulations of BSSs formation \citep{Glebbeek_2008,Glebbeek_2013}. Overall, the remnant structure shown in Figure~\ref{fig:yz_snapshot} is consistent with the expected properties of a young BSS formed through MS binary merger. The centrally concentrated hot core, rotationally flattened morphology, and thermally disturbed envelope together indicate that the remnant is undergoing post-merger thermal relaxation and contraction toward a rejuvenated MS configuration. As the merger remnant undergoes thermal relaxation, it is expected to settle toward a more stable configuration. Consequently, our 3D simulations provide initial conditions for long-term evolution calculations that follow the remnant through thermal relaxation toward the observed BSS stage. During this evolution, angular-momentum redistribution and magnetic braking can substantially modify the rotation profile and surface deformation.

\begin{figure*}
    \centering
    \includegraphics[width=0.95\linewidth]{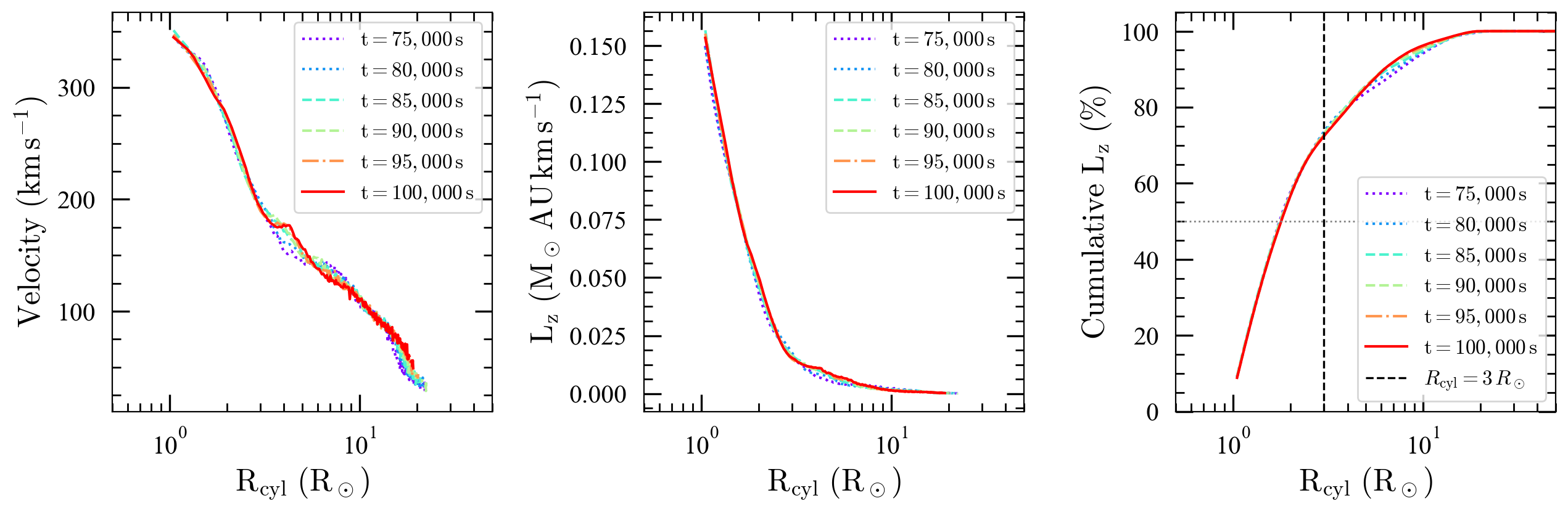}
       \caption{\textit{Left panel}: Evolution of the mass-weighted rotational velocity profile on the mid-plane. \textit{Middle panel}: The angular momentum per cylindrical radial bin $L_{\rm z}$ ($1 \, \mathrm{M_{\odot} \, AU \, km \, s^{-1}} = 2.976 \times 10^{51} \, \mathrm{g \, cm^{2} \, s^{-1}}$). \textit{Right panel}: The cumulative angular momentum fraction as a function of cylindrical radius. All profiles are shown at representative times during the post-coalescence relaxation phase ($t\,=\,75{,}000 - 100{,}000\,\mathrm{s}$). The cumulative profile confirms that approximately 72\% of the total system angular momentum is enclosed within the inner region $R_{\rm cyl}\,\lesssim \,3\,\mathrm{R_\odot}$ (dashed vertical line), while the outer envelope $R_{\rm cyl}\,\gtrsim \,3\,\mathrm{R_\odot}$ contributes the remaining 28\%. The cumulative profiles at all six epochs nearly overlap, indicating that the angular momentum distribution stabilizes rapidly after coalescence.}
    \label{fig:AM1}
\end{figure*}

\subsection{Angular momentum transfer during the merger process}
\label{sect:AMT}
The redistribution of angular momentum is a key hydrodynamic process during the merger of two MS stars. As the binary orbit shrinks, the orbital angular momentum must be redistributed within the gaseous envelope or carried away by a small amount of escaping material. During the inspiral phase, orbital angular momentum is converted into spin angular momentum of the surrounding gas, as evidenced by the rapidly rotating inner core and extended envelope seen in our simulation (Figure~\ref{fig:kepler} and Figure~\ref{fig:AM1}). This conversion is driven by tidal torques and hydrodynamic drag acting during the inspiral \citep{Schneider_2019,Mathieu_2025}. At the same time, mass transfer streams from the donor to the accretor transport angular momentum through the system, spinning up the outer layers of the merger remnant. These processes naturally lead to a strongly differentially rotating structure.

To further examine how angular momentum is distributed within the remnant, we compute the axial angular momentum $L_z$ within cylindrical radial bins. For each radial bin, the angular momentum is calculated as 

\begin{equation}\label{eq5}
L_z = \sum_i m_i (x_i v_{y,i} - y_i v_{x,i}),
\end{equation}

where the summation runs over all SPH particles within the corresponding cylindrical annulus. The middle panel of Figure \ref{fig:AM1} shows the angular momentum per cylindrical radial bin, $L_z$. As illustrated in the left panel, the angular velocity profile reveals that the merger product is not rotating as a rigid body. Instead, it maintains a distinct differential rotation structure. The angular velocity declines steeply in the inner region ($R_{\rm cyl}\,\lesssim\,3\,\mathrm{R_\odot}$) and flattens out in the outer envelope. The angular momentum peaks at small radii and declines rapidly with increasing $R_{\rm cyl}$. To confirm that the inner region genuinely dominates the angular momentum budget, we compute the cumulative integral $L_z\left(<R_{\mathrm{cyl}}\right)=\int_0^{R_{\mathrm{cyl}}} L_z \mathrm{~d} R^{\prime}$. The right panel of Figure \ref{fig:AM1} shows the cumulative integral of angular momentum. We find that approximately $\sim 72\%$ of the total system angular momentum is enclosed within the inner region ($R_{\rm cyl}\,\lesssim\,3\,\mathrm{R_\odot}$), while the outer envelope ($R_{\rm cyl}\,\gtrsim\,3\,\mathrm{R_\odot}$) contributes the remaining $\sim 28\%$. The overall shape of the angular momentum profile evolves only mildly with time. This suggests that the angular momentum distribution stabilizes shortly after the dynamical merger phase. The merger remnant therefore consists of a rapidly rotating inner region surrounded by a more slowly rotating extended envelope. Such a differentially rotating configuration is a natural outcome of the conversion of orbital angular momentum into spin during the merger process. Such differential rotation may play an important role in the subsequent evolution of the merger remnant, potentially driving angular momentum transport through hydrodynamic or magnetic instabilities \citep{Spruit2002,Dymott2023}.

\subsection{Mass loss during the merging process} 
\label{sect:mass_loss}
\begin{figure}
    \centering
    \includegraphics[width=0.88\linewidth]{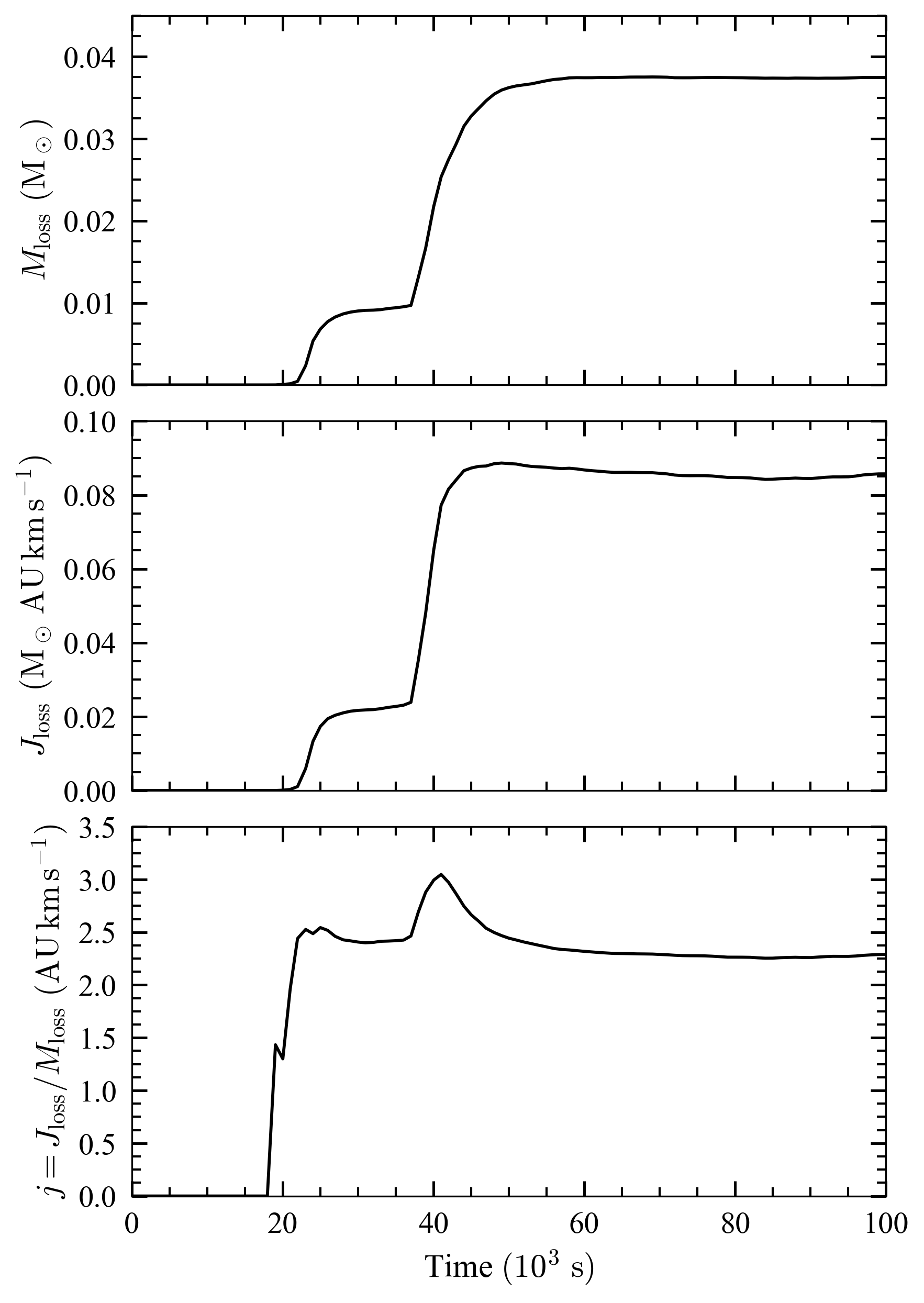}
    \caption{Dynamical evolution of mass and angular momentum loss during the merger of $2\,\mathrm{M_\odot}$ and $1\,\mathrm{M_\odot}$ MS stars. \textit{Upper panel}: Temporal evolution of the cumulative mass loss, which reaches a final value of approximately $0.037\,\mathrm{M_\odot}$. \textit{Middle panel}: Total angular momentum carried away by the ejecta. \textit{Lower panel}: The specific angular momentum of the unbound mass, $j=J_{\rm loss}/M_{\rm loss}$. Mass loss sets in at $t\simeq 21{,}000\,\mathrm{s}$, and $j$ reaches its peak of $\sim 3.0\,\mathrm{AU\,km\,s^{-1}}$ at $t\simeq 41{,}000\,\mathrm{s}$ during the main ejection associated with the final coalescence, before declining to $\sim 2.3\,\mathrm{AU\,km\,s^{-1}}$ as the remnant relaxes.}
    \label{fig:mass_loss}
\end{figure}

To estimate the mass loss from the merger remnant, we adopt an energy-based diagnostic to assess whether SPH particles are gravitationally bound to the system. Following the commonly used total specific energy criterion \citep{2006ApJ...640..441L}, we evaluate the instantaneous binding state of each particle. We compute each particle's energy using the gravitational potential $\Phi_i$ output by \texttt{Gadget-4}. The total specific energy of particle $i$ is defined as

\begin{equation}\label{eq6}
E_i=\frac{1}{2} v_i^2+u_i+\Phi_i,
\end{equation}

where $u_i$ is the specific internal energy, $v_i$ is the particle velocity in the centre-of-mass frame, and $\Phi_i$ is the gravitational potential at the particle position. We classify each particle directly by the sign of $E_i$. Particles with $E_i<0$ are gravitationally bound, whereas those with $E_i>0$ are unbound and contribute to the dynamical ejecta. Figure~\ref{fig:mass_loss} shows the total mass loss and angular momentum loss of the system as functions of time. A well-defined unbound-mass measurement requires the remnant to have settled into a single, centrally concentrated object. We therefore do not evaluate the escaping mass during the pre-merger inspiral phase, when the two stellar cores remain spatially distinct. The mass loss refers only to the coalescence phase.

We track the specific angular momentum of the unbound mass, $j=J_{\rm loss}/M_{\rm loss}$, where $J_{\rm loss}$ is the angular momentum loss and $M_{\rm loss}$ is the mass loss. The first unbound material appears at $t\simeq 21{,}000\,\mathrm{s}$, and by $t\simeq 30{,}000\,\mathrm{s}$ the cumulative mass loss has grown to $\sim 0.009\,\mathrm{M_\odot}$. This early ejection is consistent with mass loss originating from the $L_2$ Lagrange point, which carries a high leverage relative to the system's center of mass. The mass-loss rate then temporarily declines, and $M_{\rm loss}$ remains nearly constant until $t\simeq 38{,}000\,\mathrm{s}$. As the two cores complete their coalescence ($38{,}000\,\mathrm{s}\lesssim t\lesssim 48{,}000\,\mathrm{s}$), a second and stronger ejection event raises $M_{\rm loss}$ to $\sim 0.035\,\mathrm{M_\odot}$, during which $j$ reaches its peak value of $\sim 3.0\,\mathrm{AU\,km\,s^{-1}}$ at $t\simeq 41{,}000\,\mathrm{s}$. This peak reflects the ejection of high-specific-angular-momentum envelope material during the final coalescence. As the ejection mechanism then shifts to shock-driven expulsion of deeper-seated material from the stellar interiors, which carry a lower specific angular momentum than the surface layers, the ejecta become progressively less angular-momentum-rich and $j$ declines steadily to $\sim 2.3\ \mathrm{AU\,km\,s^{-1}}$. Once the remnant has settled ($t>48{,}000\,\mathrm{s}$), both $J_{\rm loss}$ and $M_{\rm loss}$ plateau at $\sim 0.087\,\mathrm{M_\odot\,AU\,km\,s^{-1}}$ and $\sim 0.037\,\mathrm{M_\odot}$, respectively. In our simulations, the total mass ejected during the dynamical merger is approximately $0.037\,\mathrm{M_\odot}$, representing $1.2\,\%$ of the initial binary mass. This modest mass loss reflects the internal structure of the low-mass progenitors. In the massive regime ($5$--$10\,\mathrm{M_{\odot}}$), the stars have radiative envelopes with steep entropy gradients and relatively centrally concentrated density profiles. Their outer layers therefore contain less mass at low binding energy, so a larger amount of energy deposition is required to drive material to $E_i>0$ \citep{Schneider_2019, Vynatheya2026}. In our $1\,\mathrm{M_{\odot}}$ accretor, the outer convective envelope is close to adiabatic and has a relatively shallow entropy gradient \citep{Kippenhahn2013, Spruit1992}. This structure favors an extended, weakly bound outer layer that can be more readily unbound when orbital energy is deposited during coalescence. However, this effect is partly offset by the strong central concentration of the low-mass models. Most of the stellar mass remains in the compact, deeply bound core and is therefore difficult to eject dynamically. The resulting mass loss is thus primarily an outer-layer phenomenon rather than a direct removal of the bulk of the stellar mass.

\begin{figure}
    \centering
    \includegraphics[width=0.88\linewidth]{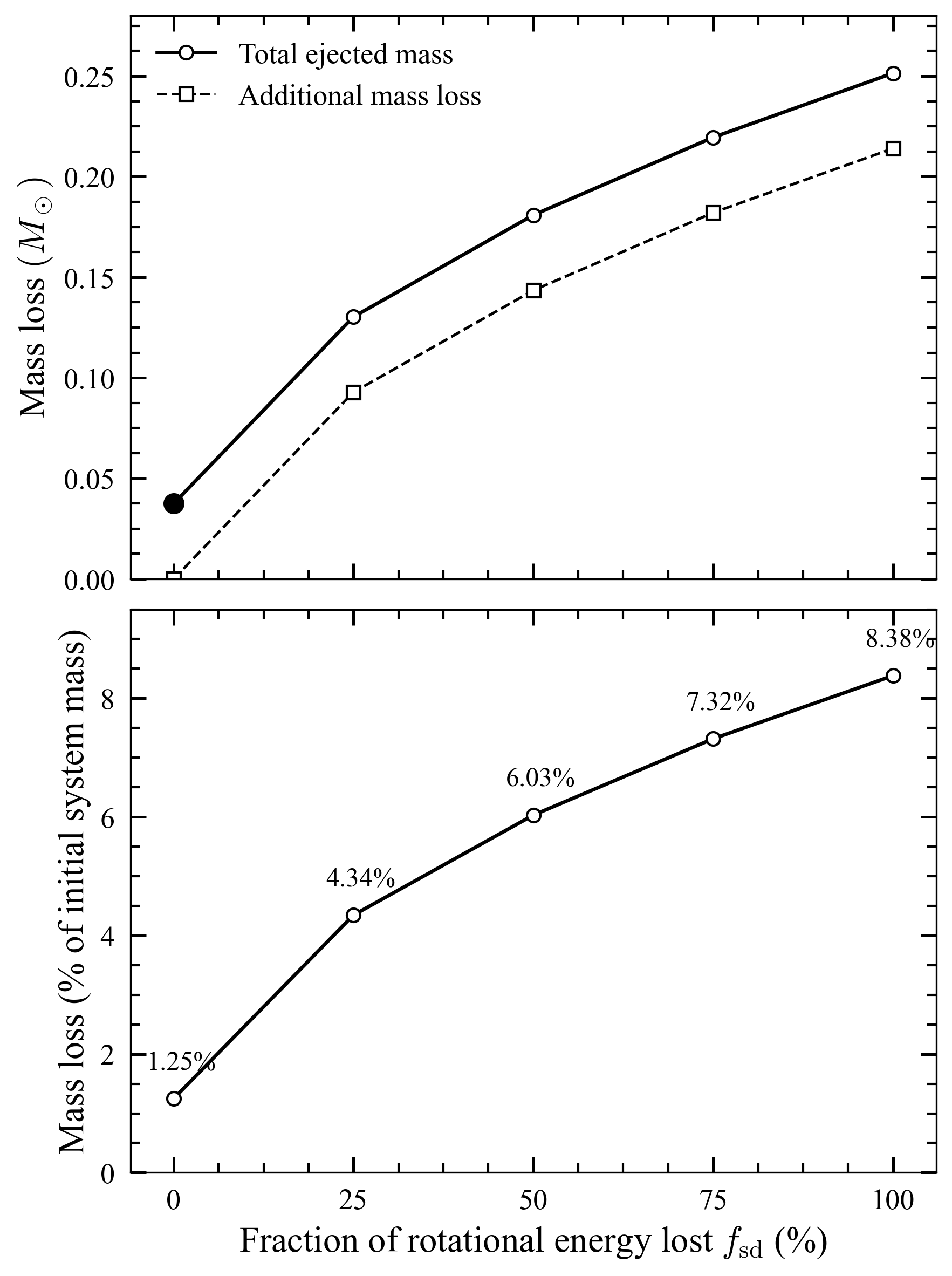}
    \caption{Additional mass loss driven by rotational energy dissipation in the merger remnant. \textit{Upper panel:} Total ejected mass as a function of the fraction of rotational energy dissipated. The merger remnant retains a substantial reservoir of rotational energy after coalescence. As this energy is progressively converted into unbinding work, the total mass loss increases monotonically. \textit{Lower panel:} Corresponding mass-loss fraction normalized to the initial system mass. The curves illustrate that the total ejecta can reach $\sim 8.4\%$ of the system mass in the limit of efficient energy dissipation. These values illustrate the energetic scale of mass that could in principle be unbound if rotational energy were converted into unbinding work with unit efficiency.}
    \label{fig:spin_down}
\end{figure}

However, the merger remnant is left in a rapidly rotating state and contains a substantial reservoir of rotational energy. As an energetic upper limit, we estimate how much additional mass could in principle be unbound if a fraction of this rotational energy were converted into unbinding work during the post-merger evolution. We do not assume that this energy is actually available for mass loss. The detailed procedure is described in Appendix~\ref{appendix:rotational_mass_loss}. Figure~\ref{fig:spin_down} shows that rotational-energy dissipation could substantially increase the total mass loss in this limiting case. If $0.25$, $0.5$, $0.75$, or $1.0$ of the rotational energy were converted into unbinding work, the total ejected mass would increase to approximately $0.130\,\mathrm{M_\odot}$, $0.181\,\mathrm{M_\odot}$, $0.220\,\mathrm{M_\odot}$, and $0.251\,\mathrm{M_\odot}$, respectively. In the extreme case of complete conversion, the total mass loss would reach $\sim 8.4\%$ of the initial system mass. To verify the energetic self-consistency of these results, we compare them with the analytical bounds derived from global energy conservation in Appendix~\ref{appendix:massloss}, which specifically address the contribution of orbital energy released during the merger. The appendix provides three clear reference points: (i) an absolute upper limit of $\sim 10\%$ (assuming the orbital energy does not contribute to binding the remnant); (ii) a physically motivated best estimate of $\sim 0.5\%$ (where the orbital energy is fully retained in the remnant's binding energy); and (iii) a conservative virial lower bound approaching $\sim 0\%$ (when internal thermal energy is also included). The 0.5\% benchmark in the appendix represents the mass-loss level achievable solely from the orbital energy released at the moment of coalescence.

\subsection{Uncertainties and implications for BSS formation in open clusters}
\label{sect:uncertainties}
In this work, we obtain the product of a recent merger. This system will undergo a long-term thermal relaxation after coalescence. This phase may be accompanied by mass loss and angular momentum redistribution \citep{heger1998,Chen_2008,Wang_2020,Schneider2026}. Previous calculations of merger remnants show that the surface can reach critical rotation during thermal expansion and subsequently spin down during contraction \citep{Schneider_2020,Schwab_2018}. Whether our eccentric merger remnants undergo similar evolution remain uncertain. Our remnant is rapidly rotating and contains substantial rotational energy after coalescence; the spin-down experiment described in Section~\ref{sect:mass_loss} shows that this reservoir corresponds to an energetic upper limit of $\sim 8.4\%$ of the initial system mass. In the future, we can input the merger products back into MESA to follow its long-term thermal and rotational evolution.

The initial 3D SPH models are in slow rigid rotation, set to co-rotate with the orbital motion at apocentre ($\Omega_0 = 2.94\times10^{-5}\,\mathrm{rad\,s^{-1}}$), contributing only $\sim 1.8\%$ of the orbital angular momentum. If the progenitor stars carry additional angular momentum prior to merger, the total post-merger angular momentum budget will be higher, potentially enhancing mass loss from the merger remnant \citep{Maeder_1999}. The distortion of the stellar structure due to centrifugal forces is particularly relevant; a rapidly rotating star develops an oblate shape. This oblateness modifies the effective Roche-lobe geometry and may therefore influence the onset and efficiency of mass transfer during the pre-merger inspiral. At the same time, the mass loss causes its initial rotation to slow down, the centrifugal support to weaken, and the star to contract. This contraction tends to inhibit the mass transfer \citep{2024A&A...682A.169H,2025A&A...698A..49H}. The efficiency of rotationally driven mass loss depends in general on the orientation of the stellar spins relative to the orbital angular momentum. In the prograde case, where spin and orbital angular momenta are aligned, enhanced centrifugal support in the outer envelope lowers the effective escape energy and facilitates mass ejection. In the retrograde case, the reduced centrifugal support tends to suppress mass loss. This dependence of mass ejection on spin orbit geometry has been recognised in the context of stellar collisions \citep{Lombardi_1996, Sills_2005} and common envelope evolution \citep{Ohlmann2016}, where the angular momentum budget of the interaction directly regulates the amount of unbound material. In our specific setup, the initial stellar models carry only this small co-rotation spin, so the post-merger remnant acquires the bulk of its spin angular momentum from the conversion of orbital angular momentum during coalescence, which is by construction prograde with respect to the orbit. Our estimate of ${\sim}8.4\%$ therefore corresponds most naturally to the prograde configuration, in which rotationally driven mass loss is enhanced. This makes our quoted value an energetic upper limit for the prograde case, while the actual additional mass loss for a system with retrograde or misaligned initial spins could be substantially lower. The efficiency of post-merger mass ejection may therefore vary significantly depending on the pre-merger spin orbit geometry, and this represents an additional source of uncertainty that future simulations with spinning progenitors should address \citep{Schneider2026}.

We note that our simulations do not include tidal torques as an independent mechanism for altering the stellar spins. Tides have two distinct effects: an instantaneous (equilibrium) tidal deformation, which responds on the dynamical timescale and is captured during the relaxation stage, and a secular tidal friction that synchronizes the stellar rotation with the orbit and aligns the spin axis with the orbital angular momentum \citep{Zahn1977,Hut1981,Zahn1989,Ogilvie2014}. The secular synchronization and alignment timescales scale steeply as $(a/R)^{6}$ \citep{Zahn1977,Hut1981,Ogilvie2014} and, for our system with $a/R\approx2.5$--$3.6$ during the pre-merger phase, are estimated to be of order $10^{8}$--$10^{9}\,\mathrm{yr}$, far exceeding the $\sim 10^{4}$--$10^{5}\,\mathrm{s}$ duration of the coalescence. Even the more efficient dynamical tide in the radiative regions of these stars, which can be resonantly amplified in eccentric systems \citep{Fuller2019}, operates on timescales orders of magnitude longer than the inspiral. Tidal friction therefore cannot synchronize or reorient the stellar spins before merger, and the spin orientation is effectively frozen at its initial value. In a real binary that instead evolves through a prolonged contact or late-inspiral phase, tidal torques would drive the spins toward a prograde, spin--orbit-aligned configuration \citep{Zahn1977,Hut1981,Zahn1989,Ogilvie2014}. This reinforces our conclusion that the prograde case is the most physically relevant configuration for the post-merger angular-momentum budget, and that the $\sim 8.4\%$ estimate quoted above is a physically motivated upper limit for this configuration.

Our simulations examine an eccentric, deep-contact merger as one possible pathway to BSS formation. Unlike simulations that follow the evolution of a circular binary from Roche-lobe overflow to coalescence \citep{Dan_2011,Schneider_2019}, our binary enters deep contact during its first close passage. Such eccentric encounters may arise from dynamical interactions or secular perturbations in multiple-star systems \citep{Hypki_2012,Perets_2014,Naoz_2014,Shariat_2025}. Our calculation therefore represents a specific dynamical merger configuration rather than the complete evolution of a mass-transfer-driven binary. Although both scenarios involve hydrodynamical interactions during coalescence, their different orbital histories can lead to different conditions at contact. The initial orbital angular momentum is particularly important for interpreting our results. As shown in Appendix \ref{app:orbital}, our eccentric configuration has approximately 52\% of the orbital angular momentum of the circular reference configuration considered there. This difference can affect the angular momentum retained by the remnant, its rotational structure, and the energy available for subsequent mass loss. In particular, the rotational-energy reservoir scales as \(E_{\rm rot}=L^2/(2I)\), where \(L\) and \(I\) are the remnant angular momentum and moment of inertia, respectively. The additional mass loss estimated in Section \ref{sect:mass_loss} therefore depends on the adopted orbital configuration and should not be interpreted as a general prediction for MS mergers. Similarly, the dynamical ejecta mass of approximately \(0.037\,\mathrm{M_\odot}\) and the resulting remnant structure characterize the specific encounter simulated here. Despite these limitations, our calculations provide quantitative constraints on the dynamical coalescence of low-mass MS stars in the mass range relevant to BSS formation in intermediate-age open clusters. They show that an eccentric, deep-contact merger can produce a centrally concentrated, differentially rotating remnant surrounded by an extended, predominantly pressure-supported envelope, while ejecting only a small fraction of the initial stellar mass. These results establish the immediate mass and angular-momentum budgets and structural properties of a potential BSS progenitor in this scenario. Their dependence on the initial eccentricity, mass ratio, and preceding binary evolution remains to be investigated through further simulations. Such comparisons will help determine how the merger configuration influences the subsequent evolution and observable properties of BSSs.

Our SPH simulation does not include magnetic fields. Magnetic fields may become important during the subsequent evolution of the merger remnant. The mass loss reported here corresponds to the prompt dynamical ejecta produced during the hydrodynamic coalescence phase. MHD simulations of stellar mergers show that magnetic fields can be amplified by shear-driven turbulence and dynamo processes. This amplification has been found in carbon-oxygen white dwarf mergers \citep{Zhu_2015} and main-sequence stellar mergers \citep{Schneider_2019}. Recent simulations of helium white dwarf mergers also show the development of large-scale ordered magnetic fields in differentially rotating remnants \citep{Pakmor_2024}. The strong differential rotation in our merger remnant may provide similar conditions for magnetic-field amplification. The dynamical importance of magnetic fields can be characterized by the plasma beta, $\beta = P_{\rm gas}/P_{\rm mag}$. Magnetic pressure exceeds thermal pressure when $\beta \lesssim 1$. During the dynamical merger phase, magnetic fields can be amplified but are expected to saturate at $\beta > 1$. \citep{Schneider_2019} find $\beta$ values of up to $\sim 100$ in their main-sequence merger simulations. Magnetic pressure is therefore unlikely to dominate the hydrodynamics on the dynamical timescale. Magnetic fields can still affect the subsequent evolution through magnetic torques. These torques can transport angular momentum from the rapidly rotating interior to the outer envelope and remove it through magnetised winds \citep{1967ApJ...148..217W,2005A&A...440L...9E,Ud-Doula_2009}. The resulting redistribution of angular momentum can modify the rotation profile and bring the outer layers closer to the local Keplerian limit. This process may lead to additional rotationally driven mass loss during the post-merger relaxation phase. Magnetic fields may also drive outflows. The role of magnetic angular-momentum transport and magnetically driven mass loss in low-mass main-sequence mergers remains uncertain. For example, magnetic torques generated by the Tayler-Spruit dynamo can efficiently redistribute angular momentum outward on evolutionary timescales, driving the rotation profile toward a more uniform configuration \citep{Spruit2002,Fuller2019,2022NatAs...6..788E,Moyano_2023}. Quantifying these effects requires MHD simulations coupled to long-term stellar evolution.

In addition to magnetic effects, radiative processes are not included in our hydrodynamic simulations. However, radiation is not expected to strongly affect the prompt dynamical ejecta during the merger phase. The coalescence occurs on a dynamical timescale of several hours to days, whereas the merger remnant remains highly optically thick, leading to a radiative diffusion timescale much longer than the duration of the dynamical merger. Therefore, most of the energy generated by shocks and orbital dissipation is temporarily stored as internal energy rather than being rapidly radiated away. Radiative processes become more important during the subsequent thermal relaxation phase, when the merger remnant contracts on a Kelvin--Helmholtz timescale. Radiative energy transport regulates the thermal structure, envelope expansion, and surface evolution, and may therefore influence delayed mass loss after the dynamical merger. A complete assessment of the total mass loss from the merger product requires coupling the 3D hydrodynamic remnant to long-term stellar evolution calculations including radiative transport.

\section{Summary and Conclusions}
\label{sect:discussion}
We performed 3D SPH simulations of the dynamical coalescence of a $2\,\mathrm{M_\odot}$ and a $1\,\mathrm{M_\odot}$ MS binary. The progenitor masses and evolutionary stages are relevant to BSS formation in intermediate-age open clusters. We adopt a bound eccentric orbit $e=0.75$ that leads to deep contact and coalescence during the first close passage. Our aim is to investigate this possible pathway to BSS formation by quantifying the dynamical mass loss, angular-momentum redistribution, and immediate structure of the merger remnant. Our main results are summarized as follows:

\begin{enumerate}
\item[(1)]
The merger proceeds through a rapid dynamical inspiral. The two stars coalesce within a shared gaseous envelope and form a single, centrally concentrated remnant surrounded by an extended envelope. Its angular velocity remains below the local Keplerian value ($\Omega/\Omega_K \lesssim 0.6$ at all radius), indicating that the extended envelope is predominantly pressure-supported rather than centrifugally supported.
\item[(2)] 
Orbital angular momentum is efficiently converted into spin angular momentum. The remnant is strongly differentially rotating and oblate. Approximately $72\%$ of the total angular momentum is contained within $R_{\rm cyl}\lesssim3\,R_\odot$, while the outer envelope contains the remaining $\sim28\%$. The angular momentum profile changes only mildly during the post-merger relaxation phase, indicating that the large-scale distribution is established shortly after coalescence.
\item[(3)] 
Only a small fraction of the total mass is dynamically ejected during the merger. Using the total specific energy of each SPH particle, including kinetic, internal, and gravitational potential energy, we find a final dynamical ejecta mass of $\simeq 0.037\,\mathrm{M_\odot}$, corresponding to $\simeq1.2\%$ of the initial binary mass. The ejecta carry a substantial specific angular momentum, with the cumulative angular momentum loss reaching $\simeq0.087\,M_\odot\,{\rm AU\,km\,s^{-1}}$. Most of the mass remains gravitationally bound to the merger remnant.
\item[(4)]
The merger remnant contains a substantial reservoir of rotational energy. As an energetic upper limit, converting this reservoir into unbinding work could raise the total mass loss to $\sim 8.4\%$ of the initial mass. 
\end{enumerate}

Overall, our simulations provide a 3D hydrodynamical simulation of the dynamical coalescence of low-mass MS stars. We find that an eccentric, deep-contact merger produces a differentially rotating remnant with an extended, predominantly pressure-supported envelope, while ejecting only a modest fraction of the initial mass during the dynamical phase. These results characterize the immediate physical state of a merger product in the mass regime relevant to BSS formation in intermediate-age open clusters. They also provide a foundation for investigating how the remnant retains angular momentum, how its resulting thermal structure and chemical composition are established, and how these properties influence its subsequent stellar evolution and observable characteristics.

\section*{Acknowledgements}
This work is supported by the National Natural Science Foundation of China (NSFC, Nos. 12288102, 12125303, 12473033, 12333008), the Strategic Priority Research Program of the Chinese Academy of Sciences (grant Nos. XDB1160303, XDB1160300, XDB1160000, XDB1160200, XDB1160201), the CAS Project for Young Scientists in Basic Research (YSBR-148), the National Key R\&D Program of China (Nos. 2021YFA1600401, 2021YFA1600403 and 2021YFA1600400), the Yunnan Revitalization Talent Support Program "YunLing Scholar" project, International Centre of Supernovae (ICESUN), Yunnan Key Laboratory of Supernova Research (No. 202505AV340004),  the New Cornerstone Science Foundation through the XPLORER PRlZE, and the Yunnan Revitalization Talent Support Program-Science\&Technology Champion Project (No.202305AB350003).


\section*{DATA AVAILABILITY}
The core data underlying this study are included in the article. Additional data that support the findings of this study are available from the corresponding author upon reasonable request.



\bibliographystyle{mnras}
\bibliography{example} 



\appendix

\section{Representative open clusters hosting blue stragglers}
\label{app:clusters}
The Galactic open clusters hosting blue straggler stars in the age range $0.9$--$1.5\,\mathrm{Gyr}$, compiled from the Gaia DR2-based catalogue of \citet{Rain_2021}, are listed in Table~\ref{tab:clusters}. These clusters motivate the choice of the $2\,\mathrm{M_\odot}+1\,\mathrm{M_\odot}$ configuration adopted as the initial condition of our merger simulation.

\begin{table}
\centering
\caption{Galactic open clusters hosting blue straggler stars in the age range 0.9--1.5 Gyr, compiled from the Gaia DR2-based catalogue of Rain et al. (2021). The columns list the cluster name, age in Gyr, distance in pc, and the number of identified blue straggler stars $N_{\rm BSS}$. The corresponding MSTO masses range from $\sim1.7$ to $\sim2.2 M_\odot$. This mass range provides an observationally motivated basis for studying main-sequence mergers involving stars of $\sim1$--$2 M_\odot$. We therefore adopt a $1+2 M_\odot$ binary merger as a representative case to investigate the mass loss and angular momentum redistribution during blue straggler formation.}
\label{tab:clusters}
\begin{tabular}{cccc}
\hline\noalign{\smallskip}
Cluster & Age [Gyr] & Distance [pc] & $N_{\rm BSS}$ \\
\hline
Berkeley~81 & 1.00 & 3534 & 1 \\
IC~166 & 1.00 & 4909 & 9 \\
NGC~2506 & 1.00 & 3114 & 14 \\
NGC~2849 & 1.00 & 5852 & 2 \\
NGC~6583 & 1.00 & 2262 & 1 \\
Tombaugh~2 & 1.02 & 9273 & 27 \\
Berkeley~29 & 1.05 & 19245 & 1 \\
NGC~2158 & 1.05 & 4535 & 39 \\
Pismis~3 & 1.05 & 2316 & 4 \\
NGC~1245 & 1.07 & 3148 & 5 \\
NGC~2243 & 1.07 & 4168 & 14 \\
NGC~2660 & 1.07 & 2970 & 2 \\
King~11 & 1.10 & 3433 & 18 \\
IC~4651 & 1.12 & 921 & 5 \\
NGC~3680 & 1.17 & 1040 & 1 \\
NGC~6005 & 1.20 & 2559 & 3 \\
King~5 & 1.26 & 2524 & 4 \\
NGC~3960 & 1.26 & 2333 & 2 \\
NGC~7044 & 1.26 & 3316 & 7 \\
Collinder~74 & 1.29 & 2453 & 5 \\
Trumpler~20 & 1.29 & 3568 & 12 \\
Gulliver~1 & 1.35 & 2837 & 3 \\
Collinder~110 & 1.41 & 2204 & 8 \\
NGC~2192 & 1.41 & 3963 & 1 \\
NGC~2627 & 1.41 & 1817 & 3 \\
Ruprecht~75 & 1.41 & 4335 & 1 \\
Gulliver~4 & 1.45 & 3042 & 4 \\
\noalign{\smallskip}\hline
\end{tabular}
\end{table}

\section{Resolution assessment of the SPH stellar models}
\label{appendix:resolution}

\begin{table*}
\centering
\caption{Mass contained below different density thresholds in the initial MESA model and the relaxed SPH realization. The columns give the density threshold, the enclosed mass in the MESA model, the corresponding mass in the relaxed SPH model, and the fraction of the total stellar mass. The small mass fractions at low densities indicate that the outermost, sparsely sampled layers contain negligible stellar mass. The close agreement between MESA and relaxed SPH values shows that the low‑density envelope is reasonably well preserved during the conversion and relaxation. This preservation supports the robustness of the subsequent merger mass‑loss calculation.}
\label{tab:density_resolution}
\begin{tabular}{cccc}
\hline
Density threshold &MESA mass &SPH relaxed mass &Fraction of total mass\\
\hline
$\rho<10^{-2}$ &$1.51\times10^{-2}M_\odot$ &$1.65\times10^{-2}M_\odot$ &$\sim0.5\%$\\
$\rho<10^{-3}$ &$1.68\times10^{-3}M_\odot$ &$2.27\times10^{-3}M_\odot$ &$<0.1\%$\\
$\rho<10^{-4}$ &$1.54\times10^{-4}M_\odot$ &$7.58\times10^{-4}M_\odot$ &$<0.03\%$\\
\hline
\end{tabular}
\end{table*}

The numerical resolution is an important consideration in 3D SPH simulations of stellar mergers. In this work, we adopt equal-mass SPH particles to represent the stellar components. The total particle numbers is $\sim 3.0\times10^6$. The particle mass resolution is determined by

\begin{equation}
m_{\rm SPH}=\frac{M_{\rm tot}}{N_{\rm SPH}},
\end{equation}

where $M_{\rm tot}$ is the total mass of the binary system and $N_{\rm SPH}$ is the total number of particles. The corresponding particle mass resolution is $\sim 1.0\times10^6$ particles per solar mass.

It is important to note that the required numerical resolution for stellar structure reconstruction and for dynamical merger simulations are not identical. Previous studies on mapping 1D stellar models into 3D particle distributions primarily assess the ability to preserve the initial stellar structure, but they do not directly establish the resolution requirement for binary interactions or merger dynamics. Therefore, we do not interpret previous resolution studies as a direct convergence criterion for the merger simulations. Because equal-mass SPH particles are used, the spatial resolution naturally decreases toward the low-density stellar surface, where the enclosed mass is small. To quantify the impact of this effect, we examine the mass contained within different density ranges of the initial MESA stellar models and their corresponding relaxed SPH realizations. The results are presented in Table~\ref{tab:density_resolution}.

The low-density outer layers contain only a small fraction of the total stellar mass. For example, the material with density below $10^{-3}\,{\rm g\,cm^{-3}}$ contributes only $\sim 10^{-3}\,M_\odot$ to the stellar mass, corresponding to less than $0.1\%$ of the total mass. Even the material below
$10^{-4}\,{\rm g\,cm^{-3}}$ contains only a negligible amount of mass. Although these regions are sampled by fewer SPH particles, their contribution to the global mass budget and to the total dynamically ejected mass is limited. Furthermore, the comparison between the MESA models and the relaxed SPH models shows that the mass distribution of the low-density regions is preserved reasonably well during the conversion and relaxation procedures. For example, the mass contained below $10^{-2}\,{\rm g\,cm^{-3}}$ changes only slightly between the original 1D model and the relaxed SPH realization, indicating that the outer envelope structure relevant for the merger calculation is not strongly affected by the adopted particle resolution. The dynamically ejected material in our simulations is mainly produced by shock heating, tidal deformation, and angular momentum redistribution during the coalescence phase. These processes occur predominantly in the dense interior and intermediate-density envelope regions, which are represented by a larger number of SPH particles. Therefore, the limited sampling of the extreme low-density surface layers is not expected to dominate the predicted prompt dynamical mass loss. The analysis demonstrates that the regions with limited particle sampling contain only a negligible fraction of the stellar mass.

\section{Quantitative relaxation diagnostics}
\label{app:relaxation}

To quantitatively assess the relaxation degree of the SPH stellar models, we compare the relaxed configurations with the corresponding 1D stellar models. Instead of relying only on the visual agreement of density profiles, we introduce three quantitative diagnostics: the deviations of density and specific internal energy profiles, and the residual gas motions. For each SPH snapshot, the radial positions of particles are used to obtain the corresponding density and specific internal energy from the original 1D stellar model through interpolation. The structural differences between the SPH configuration and the reference stellar model are calculated in logarithmic space.

The RMS deviation of the density profile is defined as
\begin{equation}
{\rm RMS}_{\rho}=\left[\frac{1}{N}\sum_{i=1}^{N}
\left(\log_{10}\rho_{{\rm SPH},i}-\log_{10}\rho_{{\rm 1D},i}\right)^2 \right]^{1/2},
\end{equation}

whereas the RMS deviation of the specific internal energy profile is defined as

\begin{equation}
{\rm RMS}_{u}=\left[\frac{1}{N}\sum_{i=1}^{N}\left(\log_{10}u_{{\rm SPH},i}
-\log_{10}u_{{\rm 1D},i}\right)^2 \right]^{1/2}.
\end{equation}

Here, $N$ represents the number of radial bins used for the comparison, $\rho_{\rm SPH}$ and $u_{\rm SPH}$ are the density and specific internal energy obtained from the SPH realization, while $\rho_{\rm 1D}$ and $u_{\rm 1D}$ are the corresponding quantities from the 1D stellar model.

In addition to the structural comparison, we evaluate the residual dynamical activity of the relaxed models using the Mach number of the gas motions. The local Mach number is calculated as

\begin{equation}
{\cal M}_i=\frac{v_i}{c_{{\rm s},i}},
\end{equation}

where $v_i$ is the particle velocity relative to the stellar centre of mass and $c_{\rm s}$ is the local sound speed. The mean Mach number is calculated as

\begin{equation}
\langle {\cal M}\rangle=\frac{1}{N}\sum_{i=1}^{N}{\cal M}_i .
\end{equation}

A relaxed stellar configuration is expected to show stable values of ${\rm RMS}_{\rho}$ and ${\rm RMS}_{u}$ over several dynamical timescales, together with highly subsonic residual motions. These diagnostics provide a reproducible criterion for evaluating whether the stellar structure has reached a dynamically stable state. We apply these diagnostics to all stellar models used in this work. Table~\ref{tab:relaxation} summarizes the relaxation properties for different stellar masses and snapshots.

\begin{table*}
\centering
\caption{ Quantitative relaxation diagnostics for different stellar masses and snapshots. The columns list the stellar model, stellar mass in $M_\odot$, elapsed time in units of the dynamical timescale $t_{\rm dyn}$, RMS deviation of the density profile ${\rm RMS}_{\rho}$ in dex, RMS deviation of the specific internal energy profile ${\rm RMS}_{u}$ in dex, mean residual Mach number $\langle M\rangle$, and median residual Mach number $M_{\rm median}$. The RMS values are calculated with respect to the corresponding 1D stellar models. The RMS deviations decrease rapidly during the initial relaxation and remain nearly constant thereafter. The residual motions are highly subsonic. These results demonstrate that the SPH models converge toward stable configurations while preserving the structure of the original 1D stellar models over several dynamical timescales.}
\label{tab:relaxation}
\begin{tabular}{ccccccc}
\hline
Model & Mass ($M_\odot$) & 
$t/t_{\rm dyn}$ &
${\rm RMS}_{\rho}$ (dex) &
${\rm RMS}_{u}$ (dex) &
$\langle{\cal M}\rangle$ &
${\cal M}_{\rm median}$ \\
\hline
MS & 2.0 & 0 & 0.172285 & 0.007100 & 0 & 0 \\
MS & 2.0 & 5 & 0.029904 & 0.066608 & 0.002818 & 0.002022 \\
MS & 2.0 & 8 & 0.032579 & 0.065429 & 0.002135 & 0.001538 \\
MS & 2.0 & 10 & 0.033983 & 0.064831 & 0.001844 & 0.001339 \\
\hline
MS & 1.0 &  0 & 0.159586 & 0.001080  & 0 & 0 \\
MS & 1.0 &  5 & 0.054975 & 0.069187 & 0.001811 & 0.001453\\
MS & 1.0 &  8 & 0.056720  & 0.063931 & 0.001474 & 0.001184 \\
MS & 1.0 &  10 & 0.057441 & 0.061369 & 0.001319 & 0.001041 \\
\hline
\end{tabular}
\end{table*}

The evolution of these diagnostics demonstrates the convergence of the relaxed stellar configurations. After the initial adjustment phase, the RMS deviations of density and specific internal energy become nearly constant, indicating that the stellar structures remain stable over multiple dynamical timescales. Meanwhile, the residual Mach numbers remain significantly below unity, confirming that the remaining fluid motions are highly subsonic. Therefore, the combination of structural convergence and reduced dynamical activity provides a quantitative assessment that the relaxed stellar models are suitable for subsequent merger simulations.

\section{Wide-orbit relaxation and the suppression of tidal oscillations}
\label{app:tidal_osc}

The wide relaxation orbit is chosen to suppress the tidal oscillations excited when the companion is introduced. When the two relaxed models are placed in orbit, each star is suddenly subjected to the companion's tidal field and responds by oscillating about its new, tidally distorted equilibrium. The amplitude of this transient response is set by the equilibrium tidal distortion, which scales as $(M_{\rm comp}/M_*)(R_*/a)^3$. At the relaxation separation $a_{\rm relax}=10\,\mathrm{R_\odot}$, this is only $\sim1\%$ for the donor ($2\,\mathrm{M_\odot}$, $2.80\,\mathrm{R_\odot}$, companion $1\,\mathrm{M_\odot}$) and $\sim0.2\%$ for the accretor ($1\,\mathrm{M_\odot}$, $0.91\,\mathrm{R_\odot}$, companion $2\,\mathrm{M_\odot}$), so the excited oscillations are correspondingly weak. Even at the merger apocentre ($r_{\rm apo}=7\,\mathrm{R_\odot}$) the distortion remains a few per cent. The relaxation runs for approximately half an orbital period $\sim17$ dynamical timescales of the donor. The wide orbit therefore keeps the tidal perturbation negligible, and each star settles toward an essentially unperturbed, self-consistent hydrostatic equilibrium before the merger orbit is imposed.

\section{Comparison of eccentric and circular orbital configurations}
\label{app:orbital}

To accelerate the coalescence, our simulation is initialized on a highly eccentric orbit ($a=4.00\,\mathrm{R_\odot}$, $e=0.75$), as motivated in Section~\ref{sect:method}. Here we quantify how the energy and angular-momentum budget of this configuration differs from that of a binary reaching Roche-lobe overflow on a circular orbit, which determines the sensitivity of our conclusions to the adopted orbital setup.

\begin{figure}
    \centering
    \includegraphics[width=\columnwidth]{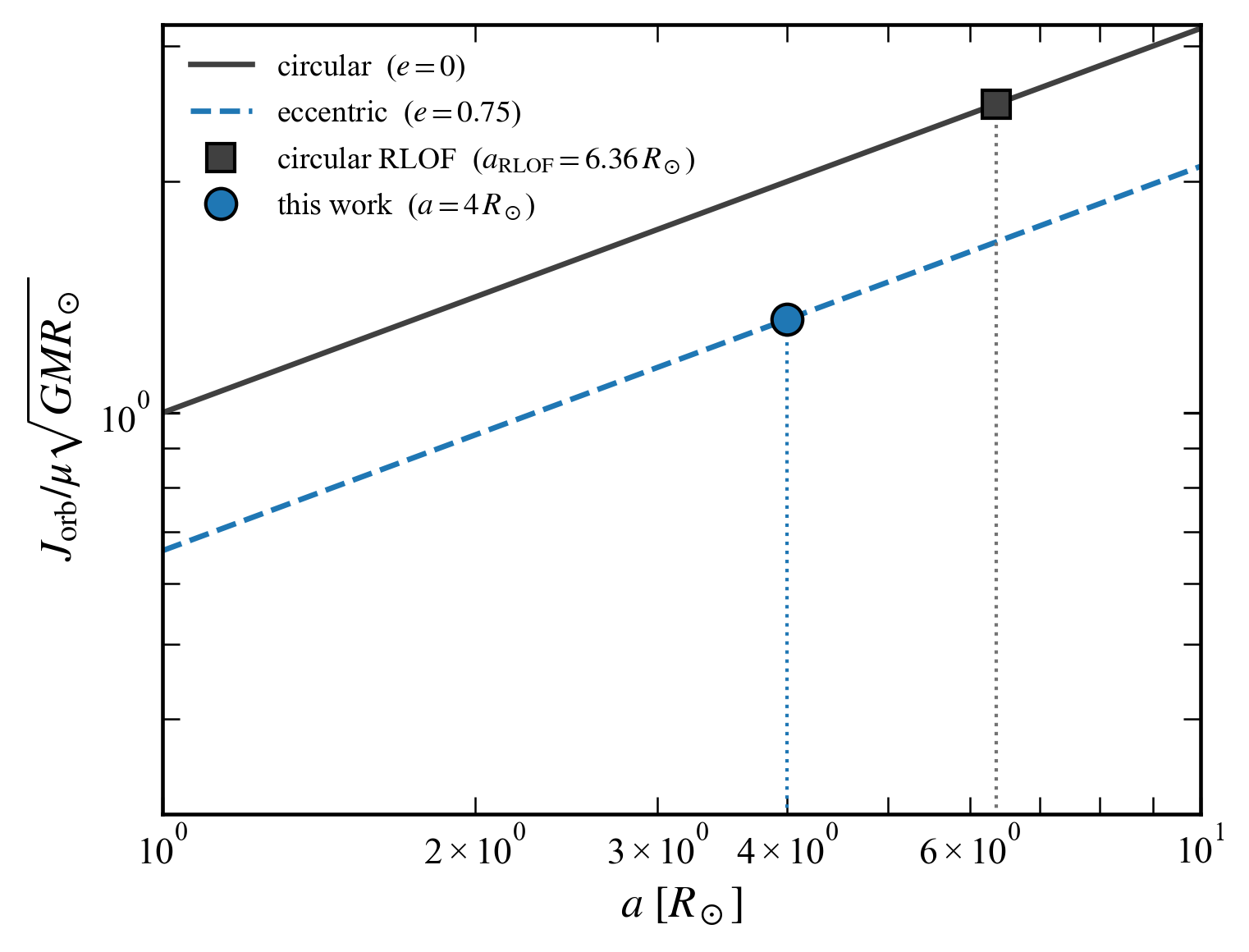}
    \caption{Orbital angular momentum of the initial conditions compared with a circular Roche-lobe-overflow binary. The solid and dashed curves show the normalized orbital angular momentum $J_{\rm orb}=\mu\sqrt{GMa(1-e^{2})}$ as a function of semi-major axis $a$ for a circular ($e=0$) and our eccentric ($e=0.75$) orbit, respectively. The filled circle marks our initial conditions ($a=4.00\,\mathrm{R_\odot}$, $e=0.75$), and the filled square marks the circular Roche-lobe-overflow configuration ($a_{\rm RLOF}=6.36\,\mathrm{R_\odot}$). Our eccentric initial conditions carry only ${\sim}52\%$ of the orbital angular momentum of the circular Roche-lobe-overflow binary.}
    \label{fig:orbital_AM}
\end{figure}

Although the eccentric orbit shortens the inspiral timescale, it does not reproduce the energy and angular-momentum budget of a binary that reaches Roche-lobe overflow through a secular circular inspiral, and it is important to quantify this difference. For a binary of total mass $M$, reduced mass $\mu$, semi-major axis $a$, and eccentricity $e$, the orbital angular momentum and energy are $J_{\rm orb}=\mu\sqrt{GMa(1-e^{2})}$ and $E_{\rm orb}=-GM_{1}M_{2}/(2a)$ \citep{BinneyTremaine2008}. Our initial conditions ($a=4.00\,\mathrm{R_\odot}$, $e=0.75$) therefore carry $J_{\rm orb}=\mu\sqrt{GMa(1-e^{2})}\approx0.66\,\mu\sqrt{GMa}$, i.e. about $66\%$ of the angular momentum of a circular orbit with the same semi-major axis. Relative to a binary that fills its Roche lobe on a circular orbit at $a_{\rm RLOF}=6.36\,\mathrm{R_\odot}$, the angular-momentum ratio is $J_{\rm orb}(a,e)/J_{\rm orb}(a_{\rm RLOF},0)=\sqrt{a(1-e^{2})/a_{\rm RLOF}}=\sqrt{1.75/6.36}\approx0.52$, so our eccentric initial conditions carry roughly half of the orbital angular momentum of the circular Roche-lobe-overflow configuration. Conversely, because $a=4.00\,\mathrm{R_\odot}<a_{\rm RLOF}$, the orbital energy is larger in magnitude by the factor $a_{\rm RLOF}/a\approx1.59$. This comparison is illustrated in Figure~\ref{fig:orbital_AM}. The implications of these differences for the inferred mass loss are discussed in Section~\ref{sect:uncertainties}.

\section{Point-mass inspiral under a fictitious damping force}
\label{app:inspiral}

\begin{figure*}
    \centering
    \includegraphics[width=\textwidth]{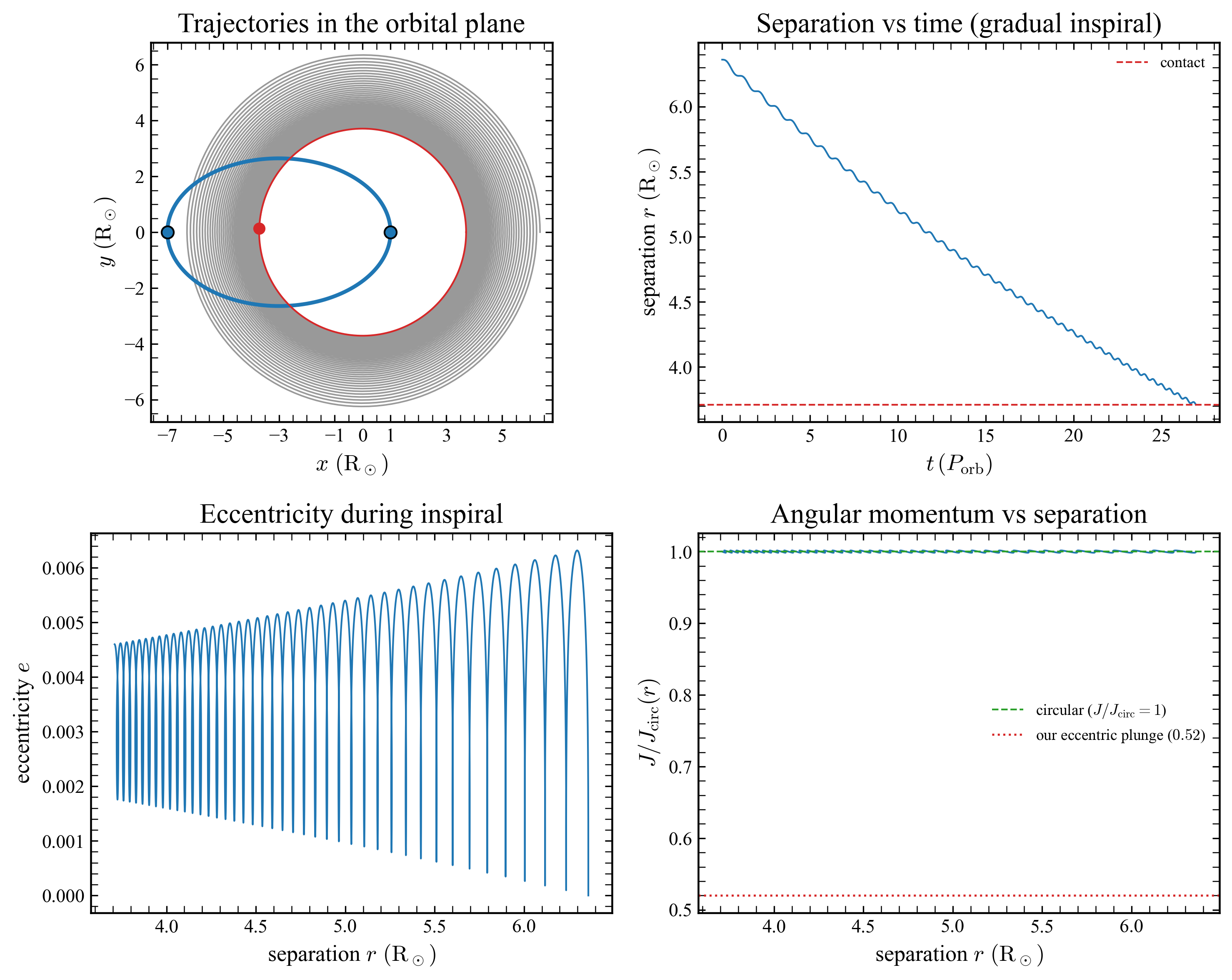}
    \caption{Point-mass inspiral of the $2+1\,\mathrm{M_\odot}$ binary: a slow inspiral stays near-circular and retains the full circular angular momentum at contact, whereas our eccentric orbit carries only $J/J_{\rm circ}\approx0.52$.
    \textit{Upper left:} Orbital trajectories in the orbital plane. The blue ellipse represents the eccentric orbit adopted in our simulations ($a=4.00\,\mathrm{R_\odot}$, $e=0.75$), with apocentre and pericentre at $x=-7.00\,\mathrm{R_\odot}$ and $x=1.00\,\mathrm{R_\odot}$, respectively. Both positions are marked on the orbit. The origin is the centre of mass of the binary. The light-grey curve shows the gradual inspiral driven by the fictitious damping force $\dot{\boldsymbol{v}}=-\boldsymbol{v}/\tau$, with $\tau=100P_{\rm orb}$. The red circle indicates stellar contact at $r=R_1+R_2=3.71\,\mathrm{R_\odot}$. The red dot marks the endpoint of the gradual inspiral at this contact radius.
    \textit{Upper right:} Orbital separation as a function of time for the gradual inspiral. The dashed red line marks the stellar contact separation. 
    \textit{Lower left:} Eccentricity as a function of separation. The orbit remains nearly circular throughout the inspiral.
    \textit{Lower right:} Specific angular-momentum ratio $J/J_{\rm circ}(r)$ as a function of separation. The dashed green line marks the circular-orbit reference ($J/J_{\rm circ}=1$), while the dotted red line indicates the value for our adopted eccentric configuration ($J/J_{\rm circ}\approx0.52$). The gradual inspiral retains nearly the full circular angular momentum at contact, whereas our adopted eccentric orbit reaches deep contact with substantially less orbital angular momentum. The angular momentum retained at contact sets the remnant spin and the rotational energy ($E_{\rm rot}=L^2/2I$) available to drive further mass loss.}
    \label{fig:inspiral}
\end{figure*}

We model the two stars as point masses and integrate their relative orbit under a fictitious velocity-damping force (a stand-in for the slow loss of orbital energy that drives a quasi-static inspiral),
\begin{equation}
\dot{\boldsymbol{v}}=-\frac{\boldsymbol{v}}{\tau}, 
\end{equation}
which has the same form as the numerical damping used during the relaxation procedure (Section~\ref{sect:method}). The initial orbit is circular, with a separation of $a_{\rm RLOF}=6.36\,\mathrm{R_\odot}$, corresponding to the onset of Roche-lobe overflow. We stop the integration when the stellar surfaces reach contact, at $r=R_1+R_2=3.71\,\mathrm{R_\odot}$. At contact, we measure the orbital eccentricity and the specific angular-momentum ratio,
\begin{equation}
\frac{J}{J_{\rm circ}(r)}
=\frac{|h|}{\sqrt{GMr}},
\end{equation}
where $h=|\boldsymbol{r}\times\boldsymbol{v}|$ is the specific orbital angular momentum of the relative motion. Here, $M=M_1+M_2$, and $\sqrt{GMr}$ is the specific angular momentum of a circular orbit at the same separation. This calculation provides a simple orbital comparison without requiring hydrodynamic simulations. The orbital evolution depends on the damping timescale $\tau$. For slow inspirals ($\tau=10$--$100\,P_{\rm orb}$), the orbit remains nearly circular at contact, with $e=0.005$--$0.043$ and $J/J_{\rm circ}=0.989$--$1.000$. A faster inspiral ($\tau\approx P_{\rm orb}$) produces a more eccentric plunge, reaching contact with $e\approx0.40$ and $J/J_{\rm circ}\approx0.93$. Our adopted initial orbit has $e=0.75$ and $J/J_{\rm circ}\approx0.52$ (Appendix~\ref{app:orbital}). It therefore represents a more extreme, lower-angular-momentum configuration than the rapidly damped inspiral considered here. These comparisons illustrate how the orbital angular momentum retained at contact depends on the inspiral history. We quantify this difference and its implications for rotationally driven mass loss in Section~\ref{sect:uncertainties}. Figure~\ref{fig:inspiral} compares the gradual inspiral with our adopted eccentric orbit.

\section{Analytical Estimate of Additional Mass Loss Driven by Rotational Energy Dissipation}
\label{appendix:rotational_mass_loss}

In the hydrodynamical simulation, the dynamical mass loss is directly determined by the SPH evolution. However, the final merger remnant may retain a significant amount of rotational kinetic energy, which can potentially be converted into thermal energy, shocks, or outflows during subsequent angular momentum redistribution. To estimate the possible additional mass loss caused by such rotational energy dissipation, we perform a post-processing analysis based on the final SPH snapshot.

This calculation is not a self-consistent hydrodynamical evolution, but an energy-budget estimate that provides an upper limit on the amount of material that can be unbound if a fraction of the rotational energy is converted into ejecting matter. The procedure consists of four steps.

\subsection{Rotational energy of the merger remnant}
We first calculate the total angular momentum of all gravitationally bound SPH particles with respect to the center of mass of the remnant:

\begin{equation}
    \vec{L} = \sum_i m_i(\vec{r}_i-\vec{r}_{\rm CM}) \times
    (\vec{v}_i-\vec{v}_{\rm CM}),
\end{equation}

where $m_i$, $\vec{r}_i$, and $\vec{v}_i$ are the mass, position, and velocity of particle $i$, respectively. The moment of inertia with respect to the rotation axis is calculated as

\begin{equation}
    I = \sum_i m_i r_{\perp,i}^{2},
\end{equation}

where $r_{\perp,i}$ is the perpendicular distance of particle $i$ from the rotation axis defined by the angular momentum vector. Assuming that the remnant rotates approximately as a rigid body for the purpose of estimating its total rotational energy, the characteristic angular velocity is

\begin{equation}
    \omega =  \frac{|\vec{L}|}{I},
\end{equation}

and the corresponding rotational kinetic energy is

\begin{equation}
    E_{\rm rot} =  \frac{1}{2}I\omega^2  =  \frac{L^2}{2I}.
\end{equation}

This provides the total reservoir of rotational energy available for possible mass ejection during subsequent angular momentum redistribution.

\subsection{Specific total energy of SPH particles}

For each SPH particle, we calculate its specific total energy, including kinetic, gravitational, and internal energy terms:

\begin{equation}
    e_{{\rm tot},i}=\frac{1}{2}|\vec{v}_i-\vec{v}_{\rm CM}|^2
    - \frac{GM_{\rm c}}{r_i} + u_i ,
\end{equation}

where $u_i$ is the specific internal energy, $r_i$ is the distance from the center of mass, and $M_{\rm c}$ is the enclosed mass used for the gravitational potential. In this analysis, we adopt $M_{\rm c}=3\,\rm M_\odot $, corresponding to the total mass of the merger remnant. Particles satisfying $e_{{\rm tot},i}>0$ are considered gravitationally unbound, while particles with $ e_{{\rm tot},i}<0$ remain bound and require additional energy to escape from the gravitational potential.

\subsection{Energy-based stripping procedure}
To estimate the amount of additional mass loss, all particles are ranked according to their specific total energy. Particles with larger $e_{{\rm tot},i}$ are less gravitationally bound and therefore require less energy to become unbound. The particles are sorted in descending order:
\begin{equation}
    e_{{\rm tot},1} > e_{{\rm tot},2} > ... > e_{{\rm tot},N}.
\end{equation}

We introduce a spin-down parameter $f_{\rm sd}\in[0,1]$, which represents the fraction of the total rotational energy dissipated during angular momentum redistribution. The available energy for mass ejection is $ E_{\rm avail} = f_{\rm sd}E_{\rm rot}$.

Starting from the least-bound particle, we sequentially determine whether the available energy is sufficient to eject each particle. For an already unbound particle, $ e_{{\rm tot},i}>0$, its mass is directly included in the ejecta mass without consuming rotational energy. For a bound particle, $e_{{\rm tot},i}<0$, the minimum energy required to unbind it is $ E_{{\rm need},i} = -e_{{\rm tot},i}m_i$. If $E_{\rm avail}\geq E_{{\rm need},i}$, the particle is considered to be ejected and the remaining available energy is updated as $E_{\rm avail}\rightarrow E_{\rm avail}- E_{{\rm need},i}$. The procedure terminates when the remaining rotational energy is insufficient to unbind the next particle.

\subsection{Spin-down sequences}

We repeat the above calculation for different rotational energy dissipation fractions:

\begin{equation}
    f_{\rm sd}=0,\ 0.25,\ 0.50,\ 0.75,\ 1.00 .
\end{equation}

This produces a sequence of predicted additional mass losses as a function of the fraction of dissipated rotational energy. The obtained mass-loss values should be interpreted as energetic upper limits, because the calculation assumes that all dissipated rotational energy is converted into unbinding material with 100\% efficiency. In realistic merger remnants, part of the dissipated energy may instead be converted into thermal energy, differential rotation, magnetic fields, or internal redistribution. Therefore, the estimated mass losses represent the maximum amount of material
that could be removed through rotational energy dissipation.

\section{Estimated analytical mass loss in the binary merger}
\label{appendix:massloss}

We estimate the mass lost during the merger of a $1\,\mathrm{M}_\odot +2\,\mathrm{M}_\odot$ MS binary with semi-major axis $a = 4.00\,\mathrm{R}_{\sun}$ and eccentricity $e = 0.75$. The high eccentricity places the pericentre at

\begin{equation}
    r_{\rm peri} = a\,(1 - e) \approx 1.00\,\mathrm{R}_\odot,
    \label{eq:rperi}
\end{equation}
which is less than the sum of the stellar radii ($R_{1} + R_{2} \approx 2.74\,\mathrm{R}_\odot$) for zero-age MS stars \citep{Tout_1996}, ensuring physical contact at pericentre and driving coalescence on a dynamical time-scale \citep{Lombardi_1996}.
The internal gravitational binding energy of each star is approximated as
\begin{equation}
    E_{\rm grav} = -\alpha\,\frac{GM^{2}}{R},
    \label{eq:Ebind}
\end{equation}
where $\alpha \approx 0.6$ for a polytropic MS interior
\citep{Lombardi_1996}.
Using the zero-age MS mass-radius relation
$R \approx (M/\mathrm{M}_\odot)^{0.8}\,\mathrm{R}_\odot$
\citep{Tout_1996}, we obtain
\begin{align}
    E_{{\rm bind},1} &\approx -2.28 \times 10^{48}\ \mathrm{erg},
    \label{eq:Ebind1} \\
    E_{{\rm bind},2} &\approx -5.23 \times 10^{48}\ \mathrm{erg},
    \label{eq:Ebind2} \\
    E_{\rm bind,before} &= E_{{\rm bind},1} + E_{{\rm bind},2}
        \approx -7.50 \times 10^{48}\ \mathrm{erg}.
    \label{eq:Ebindef}
\end{align}
The orbital energy of the binary is
\begin{equation}
    E_{\rm orb} = -\frac{GM_{1}M_{2}}{2a}
        \approx -9.49 \times 10^{47}\ \mathrm{erg}.
    \label{eq:Eorb}
\end{equation}
Note that the pericenter distance (equation~\ref{eq:rperi}) is well inside the Roche-lobe overflow regime, confirming that the orbit decays on a few dynamical time-scales through tidal dissipation.

\subsection{Upper limit: binding energy conservation}
\label{appendix:upper}
As a conservative upper limit, we neglect the contribution of orbital energy to the remnant binding energy. We require that the gravitational binding energy of the merger product $M_{f} = M_{\rm tot} - \Delta M$ equals that of the two progenitors:
\begin{equation}
    E_{\rm bind,after}(M_{f}) = E_{\rm bind,before}.
    \label{eq:upper_cond}
\end{equation}
Using the mass--radius relation $R_{f} = (M_{f}/\mathrm{M}_\odot)^{0.8}\,\mathrm{R}_\odot$
\citep{Tout_1996}, the binding energy of the merger product becomes
\begin{equation}
    E_{\rm bind,after}(M_{f})
        = -\frac{\alpha G M_{f}^{2}}{R_{f}}
        = -\frac{\alpha G M_{f}^{1.2}\,\mathrm{M}_\odot^{0.8}}{\mathrm{R}_\odot},
    \label{eq:Ebind_after}
\end{equation}
where $\mathrm{R}_\odot$ and $\mathrm{M}_\odot^{0.8}$ appear together as part of the normalisation coefficient from the mass radius relation, and do not imply
that the merger product has a radius of $1\,\mathrm{R}_\odot$.
Solving equation~(\ref{eq:Ebind_after}) with the condition
$\alpha G M_{f}^{1.2}\,\mathrm{M}_\odot^{0.8}/\mathrm{R}_\odot = |E_{\rm bind,before}|$
gives $M_{f} \approx 2.70\,\mathrm{M}_{\odot}$, implying
\begin{equation}
    \Delta M_{\rm upper} \lesssim 0.30\,\mathrm{M}_\odot
        \approx 10\ \mathrm{\%}\ M_{\rm tot}.
    \label{eq:DM_upper}
\end{equation}
This limiting case assumes that the released orbital energy does not contribute to binding the merger remnant, and therefore overestimates the mass loss.
 
\subsection{Best estimate: including orbital energy deposition}
\label{appendix:best}
In a more physically motivated scenario, the orbital energy is deposited into the merger product as heat and contributes to the internal energy budget \citep{Glebbeek_2013}.
The energy conservation condition becomes
\begin{equation}
    E_{\rm bind,before} + E_{\rm orb} = E_{\rm bind,after}(M_{f}),
    \label{eq:best_cond}
\end{equation}
which yields $M_{f} \approx 2.98\,\mathrm{M}_\odot$ and
\begin{equation}
    \Delta M_{\rm best} \approx 0.016\,\mathrm{M}_\odot
        \approx 0.5\%\,M_{\rm tot}.
    \label{eq:DM_best}
\end{equation}
 
\subsection{Virial estimate: including internal energy}
\label{appendix:virial}
As a further check, we include the
internal (thermal) energy of each star via the virial theorem.
For a self-gravitating system in hydrostatic equilibrium, the virial theorem
gives $E_{\rm int} = -\tfrac{1}{2}E_{\rm bind}$, so the total energy of each
star is
\begin{equation}
    E_{\rm tot} = E_{\rm bind} + E_{\rm int} = \tfrac{1}{2}E_{\rm bind}.
    \label{eq:virial}
\end{equation}
The energy conservation condition for the merger then becomes
\begin{equation}
    \frac{1}{2}E_{\rm bind,before} + E_{\rm orb}
        = \frac{1}{2}E_{\rm bind,after}(M_{f}),
    \label{eq:virial_cond}
\end{equation}
which gives
\begin{equation}
    E_{\rm bind,after}
        = E_{\rm bind,before} + 2\,E_{\rm orb}
        \approx -9.41\times10^{48}\ \mathrm{erg}.
    \label{eq:Ebind_virial}
\end{equation}
Solving for $M_{f}$ using equation~(\ref{eq:Ebind_after}) yields
$M_{f} \gtrsim 3.0\,\mathrm{M}_\odot$, implying
\begin{equation}
    \Delta M_{\rm virial} \approx 0\,\mathrm{M}_\odot
        \approx 0\%\,M_{\rm tot}.
    \label{eq:DM_virial}
\end{equation}

The formal solution yields \(M_f > 3\,M_\odot\), exceeding the initial total mass of the binary. This unphysical result indicates that the simplified assumptions adopted here are not fully applicable to the merger remnant, rather than implying that no mass is lost. In particular, the remnant is not in thermal equilibrium and may undergo expansion or contraction during its subsequent evolution, changing its gravitational and internal energies. Therefore, this estimate should be regarded as an illustration of the limitations of the simplified energy analysis, rather than a physical lower limit on the mass loss. All three estimates are summarised in Table~\ref{tab:massloss_estimates}.
Even the most conservative virial estimate yields a mass-loss
fraction well below the $\sim 17\%$ required by the population synthesis
models of \citet{Chen_2008}, leaving our main conclusion unchanged. 
 
\begin{table}
    \centering
    \caption{Analytical mass-loss estimates for the $1\,\mathrm{M}_\odot +
             2\,\mathrm{M}_\odot$ merger. See Appendix~\ref{appendix:massloss} for
             details of each scenario.}
    \label{tab:massloss_estimates}
    \begin{tabular}{lcc}
        \hline
        Scenario & $M_{f}\ (\mathrm{M}_\odot)$ & $\Delta M / M_{\rm tot}$ \\
        \hline
        Upper limit (binding energy only)        & 2.70 & 10\% \\
        Best estimate (+ orbital energy)         & 2.98 & 0.5\% \\
        Virial estimate (+ internal energy)      & 3.0 & 0\% \\
        \hline
    \end{tabular}
\end{table}

\bsp	
\label{lastpage}
\end{document}